\documentclass[floatfix,aps,pra,twocolumn,showpacs,superscriptaddress,10pt,nofootinbib]{revtex4-2}
\usepackage{graphicx}
\usepackage{dcolumn}
\usepackage{bm}
\usepackage{booktabs}
\usepackage[title]{appendix}
\usepackage{float}
\usepackage{hyperref}
\usepackage{ragged2e}
\usepackage{amsmath}
\usepackage{amsthm}
\usepackage{amssymb}
\usepackage{xcolor}
\usepackage{ulem} 
\usepackage{lipsum}
\usepackage{physics} 
\usepackage{mathtools}
\usepackage{graphicx}
\usepackage{soul}
\usepackage{orcidlink}
\usepackage{times}
\newtheorem{theorem}{Theorem}
\newtheorem*{corollary}{Corollary}

\newtheorem{proposition}{Proposition}

\begin{document}

\title{Complexity bounds for counterdiabatic Hamiltonian simulation \\with application to optimal-scaling quantum linear-system solving}

\author{Bento Montenegro \orcidlink{0009-0003-8186-8169}}
\email{bentomontenegro@gmail.com}
\affiliation{Albert Einstein Hospital, 05652-900, São Paulo, São Paulo, Brazil}
\affiliation{Instituto de Física Gleb Wataghin, Universidade de Campinas, Campinas, 13083-970, SP, Brazil}

\author{M. C. de Oliveira \orcidlink{0000-0003-2251-2632}}
\email{marcos@ifi.unicamp.br}
\affiliation{Instituto de Física Gleb Wataghin, Universidade de Campinas, Campinas, 13083-970, SP, Brazil}

\author{F. F. Fanchini \orcidlink{0000-0003-3297-905X
}}
\email{felipe.fanchini@einstein.br}
\affiliation{Albert Einstein Hospital, 05652-900, São Paulo, São Paulo, Brazil}

\begin{abstract}
Considerable performance gains from counterdiabatic driving in quantum optimization and quantum simulation have recently been demonstrated on IBM quantum processors. In this work, we provide general complexity bounds for digital counterdiabatic Hamiltonian simulation in terms of the strength of the driving and the rate of change of this strength along a given adiabatic path. We then show that this procedure can be combined with subsequent eigenstate filtering to yield an alternative route toward high-precision state preparation. As an application, we construct a quantum linear system solver that achieves optimal query complexity, provided constant overlap with the target solution is attained.
\end{abstract}

\maketitle

\section{Introduction}

Eigenstate preparation is a fundamental primitive for many quantum algorithms of industrial interest, including optimization, quantum simulation, and solving linear systems of equations. In healthcare, a particularly relevant application of the latter arises in computational fluid dynamics, where patient-specific simulations of cerebral aneurysms can provide valuable information for rupture risk assessment and treatment planning \cite{mut2011computational,rayz2020hemodynamics}. However, the high computational cost of such simulations remains an important barrier to their incorporation into clinical practice \cite{nita2020automated}. Developing more efficient computational methods could therefore contribute to making these technologies more accessible, particularly in resource-constrained healthcare settings.

In this context, adiabatic quantum computing provides a natural framework for eigenstate preparation, but its efficiency is usually constrained by small spectral gaps and the requirement of a sufficiently large evolution time $T$. For this reason, several methods have been proposed to accelerate this procedure. Such methods belong to a family of techniques known as ``shortcuts to adiabaticity'' \cite{shortcuts_to_adiabaticity}.

Among such methods, counterdiabatic (CD) driving has been attracting considerable attention. It consists in adding an interaction term to the adiabatic Hamiltonian $H_{AD}(f(s))$, where $s=t/T$, designed to suppress unwanted transitions out of the eigenspace of interest. This additional interaction is directly proportional to the so-called \textit{adiabatic gauge potential} (AGP), which generates the correction required to suppress nonadiabatic transitions. In fact, digitized CD protocols have been demonstrated on superconducting quantum processors with up to 156 qubits, achieving substantial improvements in quantum optimization and suppressing defect formation by up to 48\% during rapid quenches across quantum critical points \cite{Romero2025HigherOrder, Visuri2026Digitized}. Complementary demonstrations on neutral-atom processors with up to 100 atoms have shown accelerated convergence and improved optimization performance \cite{Zhang2026Analog}. These developments suggest that CD driving can be a promising strategy for quantum algorithms on current hardware and motivate a deeper understanding of the computational resources required for its implementation.

However, explicitly constructing the exact AGP requires detailed knowledge of the spectrum of $H_{AD}(f)$ at all times. To overcome this limitation, ref.\cite{Floquet_engineering} introduced an approximation to the AGP based on a truncated expansion of nested commutators of $H_{AD}(f)$ and $\partial_f H_{AD}$ with coefficients $\alpha_k(f)$. Remarkably, even low-order truncations have demonstrated promising results in suppressing diabatic transitions \cite{CD_XXZ, CD_coherence}. Hatomura \& Takahashi \cite{HatomuraTakahashi2021} and, more recently, Finzgar et al. \cite{Finzgar} provided performance guarantees for the resulting fidelity when using this approximation, but did not account for the cost of simulating the corresponding digitized CD dynamics. Although this last question was partially addressed by Hatomura \cite{Hatomura2023}, his analytical results rely on the strong assumption that the CD evolution exactly tracks the desired instantaneous eigenstate of the reference Hamiltonian and do not explicitly account for the computational cost of implementing the individual terms of a general nested-commutator approximation to the AGP.

In the present work, we provide general complexity bounds for the digital simulation of CD dynamics in terms of the strength of the driving for any set of CD coefficients $\alpha_k(f)$ and the rate of change of this strength along a given adiabatic path defined by $f(s)$. Specifically, for a fixed AGP truncation order $d$, we show that, under standard Hamiltonian-simulation assumptions, the query complexity of a first-order Trotter implementation for a target simulation error $\epsilon_{\mathrm{dig}}$ is given by
\begin{equation}
    Q_{\mathrm{prep}} = \mathcal O \left(
    \beta_{\max}\sqrt{\Lambda}
    + \frac{\Lambda}{\epsilon_{\mathrm{dig}}}
    \log\frac{\Lambda}{\epsilon_{\mathrm{dig}}}
    \right),
\end{equation}
where $\Lambda \equiv \max_{s,k}\{|f'(s)|^2, |f'(s)\alpha_k(s)|^2, |(f'(s)\alpha_k(s))'|\}$ and $\beta_{\max}$ is the maximum block-encoding normalization factor among the individual Hamiltonian terms. We remark that, beyond accounting for the cost of splitting the nested commutators into separate exponentials, our bounds neither require the CD evolution to exactly track an instantaneous eigenstate nor impose any restrictions on the initial state of the evolution. We then specialize these results to a family of CD coefficients motivated by the scaling of the Chebyshev coefficients of Finzgar et al.,
\begin{equation}
    \alpha_k(f) = \frac{L_k(a_1,\ldots,a_n)}{\Delta_*(f)}, \qquad k = 1,\ldots,d,
\end{equation}
where $\Delta_*(f)$ is the instantaneous spectral gap of $H_{AD}(f)$ or a lower bound for it. The preconstants $L_k$ can be conveniently tailored to the application at hand. By combining these coefficients with a gap-adapted interpolation schedule, we show that the query complexity of a first-order Trotter implementation of the resulting CD dynamics is given by
\begin{equation}
    Q_{\mathrm{prep}} = \mathcal O \left(
    \beta_{\max}L_{\max}\mathcal N_\Delta
    + \frac{L_{\max}^2\mathcal N_\Delta^2}{\epsilon_{\mathrm{dig}}}
    \log\frac{L_{\max}^2\mathcal N_\Delta^2}{\epsilon_{\mathrm{dig}}}
    \right),
\end{equation}
where $L_{\max}=\max\{1,|L_1|,\ldots,|L_d|\}$ and
\begin{equation}
    \mathcal N_\Delta = 2 \int_0^1 \frac{df}{\Delta_*(f)}
\end{equation}
characterizes the integrated inverse-gap profile of $H_{AD}(f)$. This result establishes an explicit connection between the spectral properties of the Hamiltonian and the computational resources required to digitally implement approximate CD dynamics. Moreover, whenever the resulting state attains $\Omega(1)$ overlap with the eigenstate of interest, we can combine CD driving with eigenstate filtering \cite{polyfilter} to achieve arbitrary preparation accuracy with a logarithmic dependence on the final precision. These results may pave the way for the development of new efficient quantum algorithms for eigenstate preparation.

As an application of this framework, we consider the quantum linear system problem (QLSP), which consists of preparing a quantum state $\ket{\tilde{x}}$ approximating the normalized solution $\ket{x}\propto A^{-1}\ket{b}$, where $A\in\mathbb{C}^{N\times N}$ is an invertible matrix satisfying $\|A\|=1$ and $\ket{b}\in\mathbb{C}^N$ is a normalized state. The QLSP has attracted considerable attention due to the potential of quantum algorithms to achieve an exponential advantage with respect to the system dimension $N$, under suitable input-access assumptions.

By applying our results to the QLSP Hamiltonian, whose gap in the Hermitian positive-definite case is lower bounded by $\Delta_*(f)=1-f+f/\kappa$, where $\kappa$ is the condition number of $A$, we obtain $\mathcal N_\Delta=\mathcal O(\log\kappa)$. Consequently, for CD coefficients with $L_{\max}=\mathcal O(\log\kappa)$, the resulting query complexity is
\begin{equation}
    Q_{\mathrm{prep}} = \mathcal O\left(
    \beta_{\max}\log^2\kappa
    + \frac{\log^4\kappa}{\epsilon_{\mathrm{dig}}}
    \log\frac{\log^4\kappa}{\epsilon_{\mathrm{dig}}}
    \right),
\end{equation}
which is sublinear in $\kappa$ for constant block-encoding normalization factors and fixed digital preparation error. Conditioned on achieving $\Omega(1)$ overlap with the actual QLSP solution, the subsequent application of eigenstate filtering yields, for constant block-encoding normalization factors, the overall optimal query complexity $\mathcal O(\kappa\log(1/\epsilon))$, where $\epsilon$ is the target infidelity. This establishes a route towards optimal-scaling quantum linear-system solving through time-dependent Hamiltonian simulation. Moreover, our numerical results for both Hermitian positive-definite and non-Hermitian QLSP instances demonstrate that substantial target-state overlaps can be achieved with low-order CD expansions and only a small fixed number of Trotter layers.

\section{Results}\label{sec:results}

\subsection{Impulse-regime condition}
\label{subsec:modified_schedule}

Adiabatic quantum algorithms aim to evolve an eigenstate of a Hamiltonian $H_0$ into the corresponding eigenstate of a Hamiltonian $H_1$, which encodes the solution to a problem of interest. For a total execution time $T$, the most common choice is the interpolation
\begin{equation}\label{eq:interpolation_Hamiltonian}
    H_{AD}(f(s)) = (1 - f(s)) H_0 + f(s)H_1
\end{equation}
where we parameterize time with a \textit{schedule function} $f(s) \in [0,1]$, $s = t/T$. In the presence of counterdiabatic driving, however, the full Hamiltonian contains an additional contribution proportional to the \textit{adiabatic gauge potential} (AGP), which is designed to suppress unwanted transitions out of an eigenstate of interest:
\begin{equation}\label{eq:H_full}
    H(f(s)) = H_{AD}(f(s)) + \frac{f'(s)}{T} \mathcal A(f(s)).
\end{equation}

Note that the counterdiabatic contribution becomes significant if the execution time $T$ is sufficiently small. This regime is called the \textit{impulse regime}, and can be characterized by the condition \cite{CD_coherence}
\begin{equation}\label{eq:impulse_regime}
    \max_{s\in[0,1]}
    \left|
    \frac{f'(s)}
    {T\Delta_{\mathrm{min}}}
    \right|
    \gg 1.
\end{equation}
Using this, the following result shows that choosing runtimes proportional to the minimum spectral gap of $H_{AD}(f(s))$ is sufficient to reach the impulse regime asymptotically, regardless of the particular choice of schedule function.

\begin{proposition}\label{prop:impulse_regime_condition}
    (Sufficient condition for the impulse regime.) Let $H_{AD}(f(s))$ satisfy $\|H_{AD}(f(s))\| = \mathcal O(1)$, $\forall f \in [0,1]$. Let $\Delta_{\mathrm{min}} = \min_{s\in[0,1]} |E_1(s) - E_0(s)|$ be the minimum spectral gap of $H_{AD}(f(s))$ along the adiabatic path. Then, in order to satisfy the impulse-regime condition as given by eq.\eqref{eq:impulse_regime}, it is sufficient to choose
    \begin{equation}
        T = \mathcal O \left( \Delta_{\mathrm{min}} \right).
    \end{equation}
\end{proposition}

\begin{proof}
Since $f(1)-f(0)=1$, the mean value theorem implies $\max_s|f'(s)|\geq1$. Hence,
\[
\max_{s\in[0,1]}
\left|\frac{f'(s)}{T\Delta_{\mathrm{min}}}\right|
\geq \frac{1}{T\Delta_{\mathrm{min}}}.
\]
Thus, choosing $T=\mathcal O(\Delta_{\mathrm{min}})$ is sufficient to satisfy the impulse-regime condition when $\Delta_{\mathrm{min}}$ is sufficiently small.
\end{proof}

By making the contribution of the adiabatic Hamiltonian asymptotically negligible, this short-time regime plays an important role in the digital complexity analysis developed in the next section.

\subsection{Query complexity with first-order Trotterization}
\label{subsec:CD_Trotter_analysis}

Building the exact AGP is impractical, since it requires knowledge of the instantaneous spectrum of $H_{AD}(f(s))$. For this reason, strategies have been developed to approximate this quantity without explicit diagonalization \cite{shortcuts_to_adiabaticity}. A particularly useful approach is the \textit{nested-commutator expansion}, introduced in ref.\cite{Floquet_engineering} and subsequently explored in several contexts \cite{CD_XXZ, CD_coherence}. In this approximation, we take
\begin{equation}\label{eq:approximate_AGP}
    \mathcal A_d(f) = i\sum_{k=1}^{d} \alpha_k(f)C_{2k-1}(f),
\end{equation}
where
\begin{equation}
    C_j(f) \equiv \underbrace{[H_{AD},[H_{AD},\ldots,[H_{AD}}_{j\ {\rm times}},\partial_f H_{AD}]]].
\end{equation}
Under suitable assumptions, we analyze the cost of digitally simulating the evolution defined by eq.\eqref{eq:H_full} with the exact AGP replaced by eq.\eqref{eq:approximate_AGP}.

We start by considering a general time-dependent Hamiltonian written as
\begin{equation}
    H(s)=\sum_{k=1}^{r} H_k(s),
    \qquad s = \frac{t}{T} \in[0,1],
\end{equation}
and subdividing the evolution into $M$ intervals of length $\delta s=1/M$. In this case, the exact operator
\begin{equation}
    U(1)=
    \mathcal{T}
    \exp\left[
    -iT\int_0^1 H(s)\,ds
    \right]
\end{equation}
can be approximated by the first-order product formula
\begin{equation}\label{eq:Trotter_decomposition}
    \widetilde U(1)
    =
    \prod_{m=1}^{M}
    \prod_{k=1}^{r}
    e^{-iT H_k(s_m)\delta s}.
\end{equation}
Combining the standard bounds for time discretization and termwise splitting given in refs.\cite{An_Dong_time_dependent_Hamiltonian_simulation,Childs_Trotter_bounds},
the final error in using this approximation can be bounded as
\begin{equation}\label{eq:Trotter_error}
\begin{split}
    \|U(1)-\widetilde U(1)\|
    \leq&
    \frac{T}{2M}
    \max_{s\in[0,1]}
    \left\|
    \sum_k H'_k(s)
    \right\|
    \\
    &+
    \frac{T^2}{2M}
    \max_{s\in[0,1]}
    \sum_{j<k}
    \|[H_j(s),H_k(s)]\|.
\end{split}
\end{equation}
The first term accounts for freezing the time-dependent Hamiltonian within each interval, while the second arises from splitting the frozen Hamiltonian into separate exponentials. For the reader's convenience, we provide in the SI the explicit derivation of this result with the present notation.

We apply eq.\eqref{eq:Trotter_decomposition} to the Hamiltonian in eq.\eqref{eq:H_full},
\begin{equation}\label{eq:CD_Trotter_decomposition}
    \widetilde U(1)
    =
    \prod_{m=1}^{M}
    e^{-iT H_{AD}(s_m)\delta s}
    \prod_{k=1}^{d}
    e^{f'(s_m)\alpha_k(s_m)
    C_{2k-1}(s_m)\delta s},
\end{equation}
and separate the resulting Trotter error into three contributions
\begin{equation}\label{eq:CD_Trotter_error}
    \begin{split}
        &\|U-\widetilde U\| \leq \underbrace{\frac{T}{2M} \max_s \left\| H_{AD}'(s) + \frac{1}{T} \frac{d}{ds} \left(f'(s)\mathcal A_d(s)\right) \right\|}_{\mathrm{time\ discretization}}\\
        &+\underbrace{\frac{T}{2M}\max_s |f'(s)|\sum_{k=1}^{d}|\alpha_k(s)|\|[H_{AD}(s),C_{2k-1}(s)]\|}_{\mathrm{AD-CD\ splitting}}\\
        &+\underbrace{\frac{1}{2M}\max_s |f'(s)|^2\sum_{j<k}|\alpha_j(s)\alpha_k(s)|\|[C_{2j-1}(s),C_{2k-1}(s)]\|.}_{\mathrm{CD-CD\ splitting}}
    \end{split}
\end{equation}
Then we analyze each term on the RHS separately. The final result is stated below.

\begin{theorem}\label{thrm:number_trotter_layers}
(Sufficient number of layers for counterdiabatic first-order Trotterization.) Let $H_{AD}(f)$ be a reference Hamiltonian satisfying $\|H_{AD}(f)\|,\|\partial_f H_{AD}\|, \|\partial_f^2 H_{AD}\|=\mathcal O(1)$ for all $f\in[0,1]$. For fixed expansion order $d$, continuously differentiable CD coefficients $\alpha_k(f)$,
and a twice continuously differentiable schedule function $f(s)$
satisfying $f(0)=0$ and $f(1)=1$, define
\begin{equation}
    \Lambda =
    \max_{\substack{s\in[0,1]\\1\leq k\leq d}}
    \left\{
    |f'(s)|^2,
    |f'(s) \alpha_k(f)|^2,
    \left|
    \frac{d}{ds}\left(f'(s)\alpha_k(f)\right)
    \right|
    \right\}.
\end{equation}
For an execution time as given by the impulse regime condition (Proposition \ref{prop:impulse_regime_condition}), the CD evolution can be approximated by the first-order product formula in eq.\eqref{eq:CD_Trotter_decomposition} to digital preparation error $\epsilon_{\mathrm{dig}}$ using
\begin{equation}\label{eq:number_trotter_layers}
    M=\mathcal O\left(
    \frac{\Lambda}{\epsilon_{\mathrm{dig}}}
    \right)
\end{equation}
Trotter layers.
\end{theorem}

The proof with detailed bounds, including the dependence on the
fixed expansion order $d$, can be found in the SI. It consists
in using the definition of $\Lambda$ to show that the error
contributions on the RHS of eq.\eqref{eq:CD_Trotter_error} satisfy
\begin{align}
    \epsilon_{\mathrm{disc}}
    &=
    \mathcal O\!\left(
    \frac{T\sqrt{\Lambda}+\Lambda}{M}
    \right),
    \\
    \epsilon_{\mathrm{AD-CD}}
    &=
    \mathcal O\!\left(
    \frac{T\sqrt{\Lambda}}{M}
    \right),
    \\
    \epsilon_{\mathrm{CD-CD}}
    &=
    \mathcal O\!\left(
    \frac{\Lambda}{M}
    \right).
\end{align}
Then, because $T=\mathcal O(\Delta_{\mathrm{min}})$ vanishes for asymptotically small gaps, and $\Lambda\geq\max_s|f'(s)|^2\geq1$, we have
\begin{equation}
    \|U-\widetilde U\|
    =
    \mathcal O\!\left(
    \frac{\Lambda}{M}
    \right).
\end{equation}
Thus, choosing $M$ as in the statement of the Theorem is sufficient to achieve target precision $\epsilon_{\mathrm{dig}}$.

However, the number of layers in a product formula does not by itself determine the total number of queries to the reference Hamiltonian. We must also account for the simulation cost of each individual exponential in the product. Using quantum signal processing (QSP) \cite{Low_Chuang_qubitization, Berry_Childs_2015}, the query cost is bounded by
\begin{equation}\label{eq:qsp_H_sim_query_complexity}
    Q_{\mathrm{prep}} = \mathcal O \left(
    \sum_j \beta_j|\theta_j| +
    M \log \frac{M}{\epsilon_{\mathrm{dig}}}
    \right),
\end{equation}
where $|\theta_j|$ is the angle of each exponential in the product and $\beta_j$ is the block-encoding normalization factor of the corresponding Hamiltonian term, namely $H_{AD}(f(s))$ or $iC_{2k-1}(f(s))$ for $k=1,\ldots,d$. We assume that each block encoding can be implemented using $\mathcal O(1)$ queries to the underlying input oracles, as is the case for standard sparse-access block encodings (see, e.g., Lemma 48 of ref.\cite{Gilyen2019QSVT}), and define $\beta_{\max}=\max_j\beta_j$.

\begin{theorem}\label{thrm:final_Trotter_query_complexity}
    (Total query complexity for counterdiabatic first-order Trotterization.) Under the assumptions of Theorem \ref{thrm:number_trotter_layers} and the above block-encoding assumptions, the CD evolution defined by eq.\eqref{eq:CD_Trotter_decomposition} can be approximated to digital preparation error $\epsilon_{\mathrm{dig}}$ with total query complexity
    \begin{equation}
        Q_{\mathrm{prep}} = \mathcal O \left(
        \beta_{\max}\sqrt{\Lambda} +
        \frac{\Lambda}{\epsilon_{\mathrm{dig}}}
        \log \frac{\Lambda}{\epsilon_{\mathrm{dig}}}
        \right),
    \end{equation}
    for $0<\epsilon_{\mathrm{dig}}\leq 1/2$. In particular, if $\beta_{\max}=\mathcal O(1)$, the second term dominates.
\end{theorem}

\begin{proof}
    For the adiabatic contribution, the sum of the corresponding evolution angles satisfies
    \[
        \frac{T}{M}\sum_{m=1}^M 1
        = T = \mathcal O(\Delta_{\mathrm{min}}),
    \]
    and therefore vanishes asymptotically. Moreover, using the definition of $\Lambda$, the CD contribution yields
    \[
    \begin{aligned}
        &\frac{1}{M}\sum_{m=1}^M
        |f'(s_m)|\sum_{k=1}^d|\alpha_k(s_m)|\\[4pt]
        &\leq \frac{1}{M}\sum_{m=1}^M d\sqrt{\Lambda}\\[4pt]
        &= \mathcal O(\sqrt{\Lambda}),
    \end{aligned}
    \]
    where we used that the expansion order $d$ is fixed. Therefore, if each exponential is implemented with precision $\Theta(\epsilon_{\mathrm{dig}}/M)$, eq.\eqref{eq:qsp_H_sim_query_complexity} and Theorem \ref{thrm:number_trotter_layers} yield
    \[
        Q_{\mathrm{prep}} = \mathcal O\left(
        \beta_{\max}\sqrt{\Lambda} +
        \frac{\Lambda}{\epsilon_{\mathrm{dig}}}
        \log\frac{\Lambda}{\epsilon_{\mathrm{dig}}}
        \right).
    \]
    Since $\Lambda\geq\max_s|f'(s)|^2\geq1$ and $0<\epsilon_{\mathrm{dig}}\leq1/2$, the first term under the $\mathcal O$ symbol is asymptotically dominated by the second whenever $\beta_{\max}=\mathcal O(1)$.
\end{proof}

Note that the above theorems hold independently of the particular choice of CD coefficients and schedule function. In sec. \ref{sec:schedule_and_CD_ansatz}, we show that choosing CD coefficients scaling with the inverse gap profile of $H_{AD}(f(s))$ and a gap-dependent schedule function yields a flexible method for efficiently implementing the resulting CD dynamics.

\subsection{Improved precision with eigenstate filtering}

Although Finzgar et al. \cite{Finzgar} provided fidelity guarantees for CD coefficients having a similar scaling to our ansatz in eq.\eqref{eq:CD_coefficients_ansatz}, their bounds require a truncation order $d\sim\Delta_{\mathrm{min}}^{-1}$, which can quickly become impractical. Here we propose a different route and show that one can retain a (possibly small) fixed truncation order $d$ and combine the resulting state with the QSP-based eigenstate filtering procedure introduced by Lin \& Tong \cite{polyfilter} to achieve high preparation precision. In other words, whenever an expansion order $d$ is chosen so that the CD evolution yields a state having a constant overlap with the desired eigenstate of $H_1$, we can use eigenstate filtering to efficiently improve the final precision $\epsilon$ to arbitrary accuracy. This procedure provides the ground for many quantum algorithms, including optimal-scaling quantum linear system solvers \cite{Costa2022, randomization_method, Dalzell_shortcut_method}. In our case, it also allows us to work with a low expansion order without spoiling the Trotter analysis of the previous section (see the proof of Theorem \ref{thrm:number_trotter_layers} in the SI).

Assume without loss of generality that we are interested in the eigenstate of $H_1$ corresponding to the eigenvalue $\lambda = 0$ (if this is not the case, we can always consider the shifted Hamiltonian $H_1 - \lambda I$). If the gap of $H_1$ is denoted by $\Delta$ and a block-encoding 
\begin{equation}\label{eq:block_encoding_H1}
    U_{H_1} = 
    \begin{pmatrix}
        H_1/\beta_{H_1} & *\\
        * & *
    \end{pmatrix}
\end{equation}
can be constructed as input, the eigenstate filtering procedure costs $\mathcal O((\beta_{H_1}/\Delta)\log(1/\epsilon))$ queries to the block encoding of $H_1$. The block-encoding normalization factor $\beta_{H_1}$ generally depends on the input-access model. For instance, given sparse-access oracles for an $s$-sparse Hamiltonian with $\|H_1\|\leq 1$, one can construct a block encoding with $\beta_{H_1}=s$ \cite{Gilyen2019QSVT}. We summarize the eigenstate filtering procedure in sec.\ref{subsec:eigenstate_filtering} and refer to the original work for further details \cite{polyfilter}. The following Theorem can then be proved.

\begin{theorem}\label{thrm:eigenstate_filtering}
    (Improved precision with eigenstate filtering.) Let $H_1$ be a Hamiltonian with a known nondegenerate target eigenstate $\ket{\phi_0}$, whose corresponding eigenvalue $E_0 = 0$ is separated from the remaining spectrum by a gap $\Delta > 0$. If $H_1$ admits a block encoding with normalization factor $\beta_{H_1}$ and the counterdiabatic evolution defined by eq.\eqref{eq:CD_Trotter_decomposition} prepares a state $\ket{\psi_d}$ satisfying $|\langle\phi_0|\psi_d\rangle|=\Omega(1)$, then polynomial eigenstate filtering can prepare a state with fidelity $F \geq 1 - \epsilon$ using
    \begin{equation}
        Q_{\mathrm{filter}} = \mathcal O \left( \frac{\beta_{H_1}}{\Delta} \log \frac{1}{\epsilon} \right)
    \end{equation}
    queries to the block encoding of $H_1$ with constant success probability.
\end{theorem}

\begin{proof}
    Expand the state prepared by the CD evolution as
    \[
    |\psi_d\rangle
    =\gamma|\phi_0\rangle
    +\sum_{n>0}c_n|\phi_n\rangle,
    \qquad |\gamma|\geq\gamma_0>0,
    \]
    where $\gamma_0$ is independent of the spectral gap $\Delta$.

    Following the procedure in ref.\cite{polyfilter}, construct a polynomial filter $R_\ell(H_1)$ satisfying
    \[
    R_\ell(E_0 = 0)=1,
    \qquad
    |R_\ell(E_n)|\leq\eta,\quad n>0.
    \]
    After applying the filter and normalizing, the resulting fidelity satisfies
    \[
    \begin{aligned}
    F
    &\geq
    \frac{|\gamma|^2}
    {|\gamma|^2+\eta^2(1-|\gamma|^2)}\\[6pt]
    &\geq 1-\frac{\eta^2}{\gamma_0^2}.
    \end{aligned}
    \]
    Therefore, choosing $\eta=\gamma_0\sqrt{\epsilon}$ guarantees $F\geq1-\epsilon$ and the filtering polynomial has degree
    \[
    \ell=\mathcal O\left(
    \frac{\beta_{H_1}}{\Delta}
    \log\frac{1}{\epsilon}
    \right).
    \]
    According to ref.\cite{polyfilter}, the polynomial filter can be implemented with $ Q_{\mathrm{filter}} = \mathcal O(\ell)$ oracle calls to $H_1$. Moreover, the postselection probability is at least
    \[
    |\gamma|^2\geq\gamma_0^2=\Omega(1).
    \]
    as required.
\end{proof}

Note that the theorem assumes, without proof, that the CD evolution produces a state with $\Omega(1)$ overlap with the desired eigenstate of $H_1$. Whether a suitable choice of CD coefficients can guarantee such overlap remains to be established for the problem at hand. Nevertheless, we state the overall query complexity of the combined procedure as the following corollary.

\begin{corollary}\label{thrm:total_cd_filtering_complexity}
    (Query complexity of CD Hamiltonian simulation followed by eigenstate filtering.)
    Under the assumptions of Theorems \ref{thrm:final_Trotter_query_complexity}
    and \ref{thrm:eigenstate_filtering}, the combination of CD state preparation for target precision $\epsilon_{\mathrm{dig}}$ with eigenstate filtering achieves final fidelity $F\geq1-\epsilon$ with constant success probability and total query complexity
    \begin{equation}
        Q_{\mathrm{total}} = \mathcal O \left(
        \beta_{\max}\sqrt{\Lambda}
        + \frac{\Lambda}{\epsilon_{\mathrm{dig}}}
        \log\frac{\Lambda}{\epsilon_{\mathrm{dig}}}
        + \frac{\beta_{H_1}}{\Delta}\log\frac{1}{\epsilon}
        \right).
    \end{equation}
\end{corollary}

Depending on the scaling of $\Lambda$ and the block-encoding normalization factors, the query complexity may be dominated by the filtering procedure, as is the case for the application to linear systems in sec.\ref{sec:qlsp_application} when the normalization factors are constant.

\subsection{Practical choice of schedule and CD coefficients}\label{sec:schedule_and_CD_ansatz}

In order to shortcut the adiabatic path, the Hamiltonian in eq.\eqref{eq:H_full} must recover the same boundary Hamiltonians as the reference adiabatic evolution, namely, $H(0) = H_0$ and $H(1) = H_1$. This implies that the schedule function $f(s)$ must satisfy the additional boundary conditions
\begin{equation}\label{eq:CD_boundary_conditions}
    f'(0)=f'(1)=0.
\end{equation}
This is commonly enforced through the smooth schedule \cite{CD_coherence, CD_XXZ}
\begin{equation}
    \lambda(s) = \sin^2 \left( \frac{\pi}{2} \sin^2 \left( \frac{\pi s}{2} \right) \right)
\end{equation}
To the best of our knowledge, this choice has not been justified beyond its role in satisfying eqs.\eqref{eq:CD_boundary_conditions}.

Inspired by \cite{An_Lin}, we shall prove the usefulness of working instead with the schedule
\begin{equation}\label{eq:AQCp_CD_differential}
\frac{df}{ds}
=
\mathcal N_\Delta
\Delta_*(f(s))
\sin^2(\pi s),
\end{equation}
where $\Delta_*(f(s)) > 0$, $\forall s \in[0,1]$, is a lower bound for the instantaneous gap (or the exact gap profile, if it is available) and
\begin{equation}\label{eq:N_Delta}
    \mathcal N_\Delta
    =
    2 \int_0^1 \frac{df}{\Delta_*(f)}
\end{equation} 
is a normalization constant that will play an important role in the results that follow. The factor $\sin^2(\pi s)$ guarantees that the counterdiabatic boundary conditions $f'(0)=f'(1)=0$ are met, while the normalization $\mathcal N_{\Delta}$ ensures $f(1)=1$.

Additionally, motivated by the Chebyshev coefficients introduced by Finzgar et al. \cite{Finzgar}, we assume a family of CD coefficients of the form
\begin{equation}\label{eq:CD_coefficients_ansatz}
    \alpha_k(f) = \frac{L_k(a_1,...,a_n)}{\Delta_*(f)}, \qquad k = 1, 2, ..., d
\end{equation}
where the proportionality constants $L_k$ can be tailored to depend on any set of fixed problem-dependent parameters $\{a_j\}_{j=1}^n$, but not on time. Such parameters can be, for example, the fixed AGP truncation order $d$, or the condition number of a matrix, as described in sec.\ref{sec:qlsp_application}.

By directly applying eqs.\eqref{eq:AQCp_CD_differential} and \eqref{eq:CD_coefficients_ansatz} to Theorem \ref{thrm:final_Trotter_query_complexity}, the following result follows immediately.

\begin{proposition}\label{prop:inverse_gap_query_complexity}
    (Query complexity for inverse-gap CD coefficients.) Under the assumptions of Theorem \ref{thrm:final_Trotter_query_complexity}, consider the schedule function and CD coefficients defined in eqs.\eqref{eq:AQCp_CD_differential} and \eqref{eq:CD_coefficients_ansatz}, respectively. Then the CD evolution can be approximated to digital preparation error $\epsilon_{\mathrm{dig}}$ with total query complexity
    \begin{equation}
        Q_{\mathrm{prep}} = \mathcal O \left(
        \beta_{\max}L_{\max}\mathcal N_\Delta
        + \frac{L_{\max}^2\mathcal N_\Delta^2}{\epsilon_{\mathrm{dig}}}
        \log\frac{L_{\max}^2\mathcal N_\Delta^2}{\epsilon_{\mathrm{dig}}}
        \right).
    \end{equation}
where $L_{\max}=\max\{1,|L_1|,\ldots,|L_d|\}$.
\end{proposition}

\begin{proof}
    Since $\Delta_*(f)\leq 2\|H_{AD}(f)\|=\mathcal O(1)$, eq.\eqref{eq:AQCp_CD_differential} implies
    \[
        \max_s |f'(s)|=\mathcal O(\mathcal N_\Delta).
    \]
    Moreover, combining eqs.\eqref{eq:AQCp_CD_differential} and \eqref{eq:CD_coefficients_ansatz}, we obtain
    \[
        f'(s)\alpha_k(f(s))
        =L_k\mathcal N_\Delta\sin^2(\pi s),
    \]
    and therefore
    \[
        \frac{d}{ds}\left(f'(s)\alpha_k(f(s))\right)
        =\pi L_k\mathcal N_\Delta\sin(2\pi s).
    \]
    Since $L_{\max}\geq1$ and $\mathcal N_\Delta=\Omega(1)$, the definition of $\Lambda$ yields
    \[
        \Lambda=\mathcal O(L_{\max}^2\mathcal N_\Delta^2).
    \]
    The result follows directly from Theorem \ref{thrm:final_Trotter_query_complexity}.
\end{proof}

Remarkably, the resulting query complexity depends on the integrated inverse-gap profile rather than directly on the minimum spectral gap. This feature can be particularly advantageous for Hamiltonians whose gap becomes small only over restricted regions of the adiabatic path.

\subsection{Algorithm}

Using the choice of schedule function and CD coefficients of the last section, we can state the following algorithm.

\begin{enumerate}
    \item \textbf{Hamiltonian construction.}
    For a parameterization of time $f\in[0,1]$, construct an interpolation $H_{AD}(f)$ with a known gap profile $\Delta_*(f)$ connecting an initial time-independent Hamiltonian $H_0$ to a final time-independent Hamiltonian
    $H_1$ having a target eigenstate $\ket{\phi_0(1)}$.

    \item \textbf{CD coefficient prescription.}
    Choose a fixed expansion order $d$ and coefficients
    \[
        \alpha_k(f)=\frac{L_k(a_1,...,a_n)}{\Delta_*(f)},
        \qquad k=1,\ldots,d,
    \]
    where the $L_k$ may depend on fixed problem parameters $\{a_k\}_{k=1}^n$
    but not on time.

    \item \textbf{Schedule construction.}
    Determine the interpolation schedule $f(s)$, $s\in[0,1]$, from
    \[
        f'(s)=\mathcal N_\Delta\Delta_*(f(s))
        \sin^2(\pi s),
        \hspace{0.1cm}
        \mathcal N_\Delta=
        2\int_0^1\frac{df}{\Delta_*(f)}.
    \]

    \item \textbf{Digital CD evolution.}
    In the impulse regime $T=\mathcal O(\Delta_{\mathrm{min}})$, discretize $s=t/T \to \{s_1,...,s_M\}$ with $\delta s = 1/M$, and implement the first-order Trotter decomposition in eq.\eqref{eq:CD_Trotter_decomposition}, using
    \[
        M=\mathcal O\left(
        \frac{L_{\max}^2\mathcal N_\Delta^2}
        {\epsilon_{\mathrm{dig}}}
        \right)
    \]
    layers, where $L_{\max}=\max\{1,|L_1|,\ldots,|L_d|\}$.

    \item \textbf{Eigenstate filtering.}
    Provided the prepared state has $\Omega(1)$ overlap
    with the target eigenstate, apply polynomial
    eigenstate filtering as described in \cite{polyfilter} to achieve final fidelity
    $F\geq1-\epsilon$ with constant success probability.
\end{enumerate}

In the next section, we show that it is possible to apply this framework to solve linear systems with optimal query complexity.

\subsection{Application: counterdiabatic linear system solver}\label{sec:qlsp_application}

The well-known quantum linear system problem (QLSP) consists of preparing an approximate solution $\ket{\tilde x}$ to the equation $A \ket{x} = \ket{b}$, where $A$ is a given matrix satisfying $\|A\| = 1$ and $\ket{b}$ a given normalized vector \cite{QLSP_review}. Following standard practice, we first suppose $A$ Hermitian and positive-definite (PD). The generalization of the discussion to the general non-Hermitian case can be found in the SI.

It is believed that a QLSP solver achieving query complexity better than $\mathcal O(\kappa \log(1/\epsilon))$, where $\kappa = \|A\| \|A^{-1}\|$ is the condition number of $A$ and $\epsilon = \|\ket{\tilde x} - \ket{x}\|$ is a target precision, would imply the validity of \textbf{BQP} = \textbf{PSPACE}, a very unlikely possibility \cite{HHL}. This suggests that $\Omega(\kappa)$ queries to the matrix $A$ are unavoidable for any QLSP solver.

Up to this point, several adiabatic-based methods have been proposed \cite{aqc_review}. The standard choice of Hamiltonian in such methods is the interpolation in eq.\eqref{eq:interpolation_Hamiltonian} with
\begin{equation}\label{eq:qlsp_Hamiltonians}
    H_0 = 
    \begin{pmatrix}
        0 & Q_b\\
        Q_b & 0
    \end{pmatrix},\qquad
    H_1 = 
    \begin{pmatrix}
        0 & A Q_b\\
        Q_b A & 0
    \end{pmatrix}
\end{equation}
where $Q_b = I - \ket{b}\bra{b}$. As first shown by \textit{An \& Lin} \cite{An_Lin}, Schrödinger dynamics imply that if the adiabatic evolution starts at the 0-eigenstate $\ket{0, b}$ of $H_0$, it is ensured to end up in the 0-eigenstate $\ket{0, x}$ of $H_1$, even if both eigenspaces are degenerate. By choosing an appropriate schedule function (which motivates our choice in eq.\eqref{eq:AQCp_CD_differential}), the authors in that work could obtain an adiabatic method with analog runtime $T = \mathcal O(\kappa/\epsilon)$. However, the necessity of digitizing the method to account for a general Hamiltonian arising from an arbitrary matrix introduces an overhead of at least $\mathcal O(\kappa \log \kappa)$ when using the Dyson-series implementation proposed in \cite{polyfilter}. It is also clear by eq.\eqref{eq:Trotter_error} that a naive first-order Trotter decomposition would require $M = \mathcal O(\kappa^2)$ Trotter layers, which leads to an overall suboptimal QLSP query complexity. Because of that, optimal-scaling methods like \cite{Costa2022, randomization_method, Dalzell_shortcut_method} usually avoid the use of time-dependent Hamiltonian simulation. We next show that counterdiabatic dynamics can recover the possibility of using this technique efficiently.

From eqs.\eqref{eq:qlsp_Hamiltonians}, the QLSP Hamiltonian for $A \in \mathbb C^N \times \mathbb C^N$ Hermitian PD is given by
\begin{equation}\label{eq:full_qlsp_Hamiltonian}
    H_{AD}(f(s)) =
    \begin{pmatrix}
        0 & A(f(s)) Q_b\\
        Q_b A(f(s)) & 0
    \end{pmatrix}
\end{equation}
with
\begin{equation}
    A(f(s)) = (1 - f(s)) I + f(s) A.
\end{equation}
Moreover, as shown by \textit{An \& Lin} \cite{An_Lin}, the gap of this Hamiltonian is lower bounded by
\begin{equation}\label{eq:gap_lower_bound}
    \Delta_*(f(s)) = 1 - f(s) + \frac{f(s)}{\kappa}
\end{equation}
which is an affine function of $\Delta_{\mathrm{min}} = \kappa^{-1}$. Hence, for $\kappa > 1$, eq.\eqref{eq:AQCp_CD_differential} can be explicitly integrated to yield
\begin{equation}\label{eq:qlsp_schedule}
    f(s)=\frac{\kappa}{\kappa-1}
    \left[
    1-\kappa^{-\left(s-\frac{\sin(2\pi s)}{2\pi}\right)}
    \right].
\end{equation}
with
\begin{equation}
        \mathcal N_\Delta = \mathcal O(\log \kappa)\\
\end{equation}
It can be verified that the conditions $f(0) = 0$ and $f(1) = 1$ are satisfied, as well as the counterdiabatic boundary conditions $f'(0) = f'(1) = 0$.

Moreover, the freedom of choosing proportionality constants $L_k$ that may depend on specific problem parameters allows us to tune the resulting query complexity. For example, by choosing
\begin{equation}\label{eq:qlsp_ansatz}
    L_k(\kappa) = a_k \log \kappa, \qquad k=1,...,d,
\end{equation}
with $|a_k| = \mathcal O(1)$ $\forall k$, Theorem \ref{thrm:number_trotter_layers} immediately implies the following result.

\begin{proposition}\label{prop:sublinear_qlsp_layers}
    (Sublinear number of layers for QLSP state preparation.) Let $A \in \mathbb C^N \times \mathbb C^N$ be a Hermitian PD matrix with condition number $\kappa$. For fixed expansion order $d$ and CD coefficients of the form $\alpha_k(f) = a_k \log \kappa/\Delta_*(f)$, with $|a_k|=\mathcal O(1)$ and $\partial_f a_k=0$, the CD evolution defined by eq.\eqref{eq:CD_Trotter_decomposition} in the impulse regime $T = \mathcal O(\kappa^{-1})$ can be approximated to digital preparation error $\epsilon_{\mathrm{dig}}$ using
    \begin{equation}
        M = \mathcal O \left( \frac{\log^4 \kappa}{\epsilon_{\mathrm{dig}}} \right)
    \end{equation}
    Trotter layers.
\end{proposition}

This solves the $\mathcal O(\kappa^2)$ layer overhead of directly applying a first-order Trotter decomposition to the time-optimal adiabatic QLSP solver \cite{An_Lin}. Moreover, when accounting for the simulation angles, the total query complexity follows immediately from Proposition \ref{prop:inverse_gap_query_complexity}.

\begin{proposition}\label{prop:qlsp_query_complexity}
    (Total query complexity for QLSP state preparation.) Under the same assumptions of Proposition \ref{prop:sublinear_qlsp_layers} and the block-encoding assumptions of Theorem \ref{thrm:final_Trotter_query_complexity}, the CD evolution with the QLSP Hamiltonian given in eq.\eqref{eq:full_qlsp_Hamiltonian} can be approximated to digital preparation error $\epsilon_{\mathrm{dig}}$ with
    \begin{equation}
        Q_{\mathrm{prep}} = \mathcal O \left(
        \beta_{\max}\log^2\kappa
        + \frac{\log^4\kappa}{\epsilon_{\mathrm{dig}}}
        \log \frac{\log^4\kappa}{\epsilon_{\mathrm{dig}}}
        \right)
    \end{equation}
    queries to the underlying input oracles. In particular, if $\beta_{\max}=\mathcal O(1)$, the second term dominates, yielding a sublinear query complexity in $\kappa$ for fixed digital preparation error.
\end{proposition}

If stronger driving is desired, another possible choice would be $L_k(\kappa) = a_k \sqrt{\kappa}/\log \kappa$, which implies $M = \mathcal O(\kappa/\epsilon_{\mathrm{dig}})$. However, even for constant block-encoding normalization factors and fixed digital preparation error, this would lead to $Q_{\mathrm{prep}} = \mathcal O(\kappa \log \kappa)$, which is suboptimal.

At first sight, this sublinear query complexity might appear to contradict the $\Omega(\kappa)$ bound for QLSP solvers. However, there is no contradiction, since our result concerns the digital approximation of the CD evolution, without guaranteeing constant overlap with the exact QLSP solution. Whether such an overlap can be achieved for a particular problem (by using e.g. the bounds given in Finzgar et al.) is a problem we postpone to future work. Nevertheless, whenever the CD evolution reaches such $\Omega(1)$ overlap with the target QLSP eigenstate $\ket{0, x}$, eigenstate filtering can improve the final precision to arbitrary accuracy. This motivates the following proposition.

\begin{proposition}
    (Total query complexity of the counterdiabatic QLSP solver.) If the CD evolution defined by eq.\eqref{eq:CD_Trotter_decomposition} with the QLSP Hamiltonian in eq.\eqref{eq:full_qlsp_Hamiltonian} and the coefficients in eq.\eqref{eq:qlsp_ansatz} prepares a state with $\Omega(1)$ overlap with the target QLSP eigenstate $\ket{0,x}$, then, under the above block-encoding assumptions, polynomial eigenstate filtering achieves final fidelity $F\geq1-\epsilon$ with constant success probability and, for fixed digital preparation error, total query complexity
    \begin{equation}
        Q_{\mathrm{total}} = \mathcal O \left(
        \beta_{\max}\log^2\kappa
        + \log^4\kappa\log\log\kappa
        + \beta_{H_1} \kappa\log\frac{1}{\epsilon}
        \right).
    \end{equation}
    In particular, for $\beta_{\max},\beta_{H_1}=\mathcal O(1)$, we recover the optimal query complexity
    \begin{equation}
        Q_{\mathrm{total}} = \mathcal O\left(
        \kappa\log\frac{1}{\epsilon}
        \right).
    \end{equation}
\end{proposition}
Note that the CD preparation cost in Proposition \ref{prop:qlsp_query_complexity} is asymptotically dominated by the cost of eigenstate filtering. Moreover, since both $H_{AD}(f)$ and $\partial_f H_{AD}(f)$ annihilate $\ket{1, b}$, the CD terms preserve the decoupling between the degenerate zero-eigenstates of $H_1$. The state entering the filtering stage can therefore be written as
\begin{equation}
    \ket{\psi}
    =
    \gamma\ket{0}\ket{x}
    +
    \ket{\psi_0^\perp},
\end{equation}
with $\ket{\psi_0^\perp}$ orthogonal to the zero-energy subspace.

Alternative filtering constructions based on linear combinations of unitaries can achieve the same logarithmic dependence on the target precision \cite{Costa2022} with the resource tradeoff of requiring a large number of ancilla qubits. In the present work, however, the specific filtering implementation is not essential to our main argument. More relevant is the fact that a rough-precision trial state can be converted into a QLSP solution with target precision $\epsilon$ and additional complexity $\mathcal O(\beta_{H_1}\kappa\log(1/\epsilon))$.

Finally, for a practical implementation, the preconstants $a_k$ of our ansatz in eq.\eqref{eq:qlsp_ansatz} can be determined through a bounded classical optimization using the cost function
\begin{equation}\label{eq:cost_function}
    \mathcal C_\kappa (\mathbf a) = \bra{\psi(\mathbf a)} \frac{H_1^2}{H_1^2 + \kappa^{-2} I} \ket{\psi(\mathbf a)}
\end{equation}
which is a regularized version of the QAOA cost function introduced by \textit{An \& Lin} \cite{An_Lin}. The reason for regularization is that, for the original function $\langle \psi(\mathbf a) | H_1^2 | \psi(\mathbf a \rangle)$, some excited states can have energy very close to $\Delta_{\mathrm{min}}$, which might yield false optimal states that can be even orthogonal to the zero-eigenspace when using a small set of parameters $\mathbf a$. We remark that the same problem arises for the action-optimization procedure suggested by \cite{Floquet_engineering} and usually explored in the CD literature. Furthermore, in comparison to \textit{An \& Lin}'s original QAOA solver, an interesting feature of using the CD evolution combined with optimizing eq.\eqref{eq:cost_function} is that the required number of optimization parameters can be kept small, even for very small values of $\Delta_{\mathrm{min}} = 1/\kappa$. This might be particularly convenient to hybrid quantum-classical setups. The following result is then of practical interest.

\begin{proposition}\label{prop:cost_fidelity}
    Let $\ket{\psi(\mathbf a)}$ be the state output by the CD evolution defined by the Hamiltonian in eq.\eqref{eq:H_full} with a fixed set of $d$ parameters $\mathbf a = (a_1,...,a_d)$. If the cost function in eq.\eqref{eq:cost_function} can be estimated as $\mathcal C_\kappa(\mathbf a) \leq \delta/2$, where $\delta > 0$, then the final fidelity with respect to the ideal QLSP solution, $F_d(\mathbf a) = |\langle \psi(\mathbf a)| x \rangle|^2$, satisfies
    \begin{equation}
        F_d (\mathbf a) \geq 1 - \delta.
    \end{equation}
\end{proposition}

\begin{proof}
    Let $\{\ket{n(1)}\}$ denote the eigenbasis of $H_1$ and expand $\ket{\psi(\mathbf a)} = c_0 \ket{0, x} + \sum_{n>0} c_n \ket{n(1)}$. Since by construction every nonzero eigenvalue satisfies $|E_n| \geq \Delta_{\mathrm{min}}$, we have
    \begin{equation}
        \frac{1}{2} \sum_{n>0} |c_n|^2 \leq \mathcal C_\kappa(\mathbf a)  = \sum_{n>0} |c_n|^2 \frac{E_n^2}{E_n^2 + \kappa^{-2}} \leq \sum_{n>0} |c_n|^2.
    \end{equation}
    Then $\mathcal C_\kappa(\mathbf a) \leq \delta/2$ and $1 - F(\mathbf a) = \sum_{n>0} |c_n|^2$ imply $F(\mathbf a) \geq 1 - \delta$.
\end{proof}

The Proposition states that a low measured cost yields high final fidelity, a situation that must be verified in practice. As shown by the numerical results in the next section and in the SI, this approach can efficiently prepare states with substantial overlap with the exact QLSP solution, even at remarkably low preparation costs. These findings highlight the practical potential of our method as a cheap QLSP state-preparation stage for subsequent eigenstate filtering.

\subsection{Numerical simulation}\label{subsec:numerical_results}

We study the performance of the algorithm classically by simulating linear systems with dimension $16 \times 16$ and condition numbers ranging in $\kappa \in [10, 1000]$. We choose an impulse runtime $T = 10^{-3}$ and build the systems using a similar prescription to An \& Lin (Appendix F). We also set the CD coefficients as in Proposition \ref{prop:sublinear_qlsp_layers} and obtain the preconstants $a_k$ through a bounded optimization with the cost function in eq.\eqref{eq:cost_function}. In particular, the same optimization bound was set for all condition numbers in the tested range and we observed that raising this bound provided no significant improvement to the reported results. This supports the assumption $|a_k| = \mathcal O(1)$, as required by that proposition. In order to focus on the performance with respect to $\kappa$, we also set all block encoding factors to $\beta_k = 1$. More details about the simulation together with further tests supporting the present results can be found in the SI.

\begin{figure}[ht]
    \centering
    \includegraphics[width=0.5\textwidth]{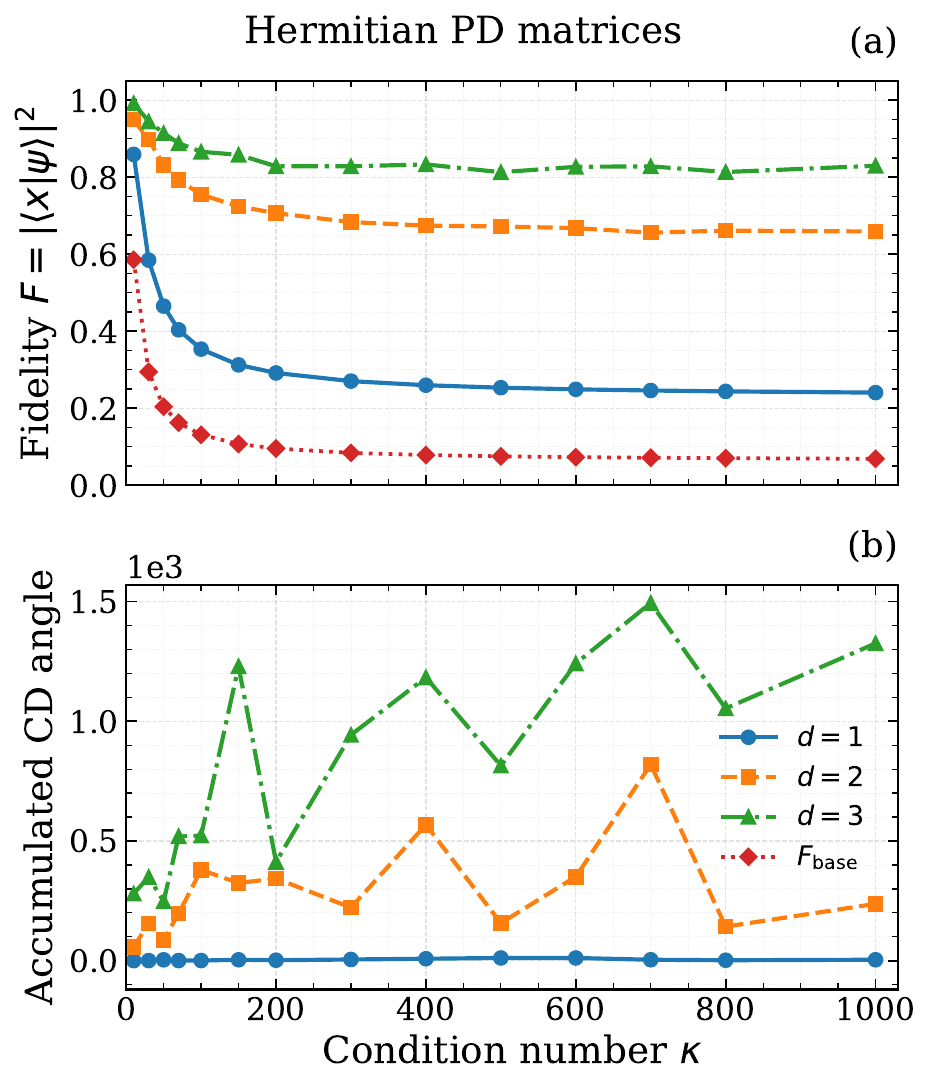}
    \caption{
    (a) Fidelities achieved by the counterdiabatic QLSP solver for Hermitian PD matrices of dimension $16\times16$ constructed according to An \& Lin's prescription \cite{An_Lin}. We considered AGP expansion orders $d\in\{1,2,3\}$ and a maximum number of Trotter layers $M_{\mathrm{max}}=6$. The preconstants $a_k$ of the CD coefficients were obtained by optimization with respective bounds $|a_k| \in \{1.0, 50.0, 100.0\}$.
    (b) Corresponding query cost of accumulated CD angles.
    }
    \label{fig:Hermitian_PD_F2_and_cost}
\end{figure}

From fig.\ref{fig:Hermitian_PD_F2_and_cost}, we see that low expansion orders $d=1,2,3$ are sufficient to achieve asymptotic fidelities $F\approx0.25$, $0.70$, and $0.80$ for the Hermitian PD case. In all cases, the fidelity remains well above the baseline $F_{\mathrm{base}} = |\langle b|x\rangle|^2$ at large $\kappa$, even though this quantity rapidly decreases. The contribution of the CD angles to the final query complexity is also displayed. Consistent with the theoretical bounds derived above, the accumulated CD angles also exhibit sublinear growth. Moreover, the asymptotic plateaus show that the solver can have no inherent fidelity deterioration with $\kappa$.

\begin{figure}[ht]
    \centering
    \includegraphics[width=0.5\textwidth]{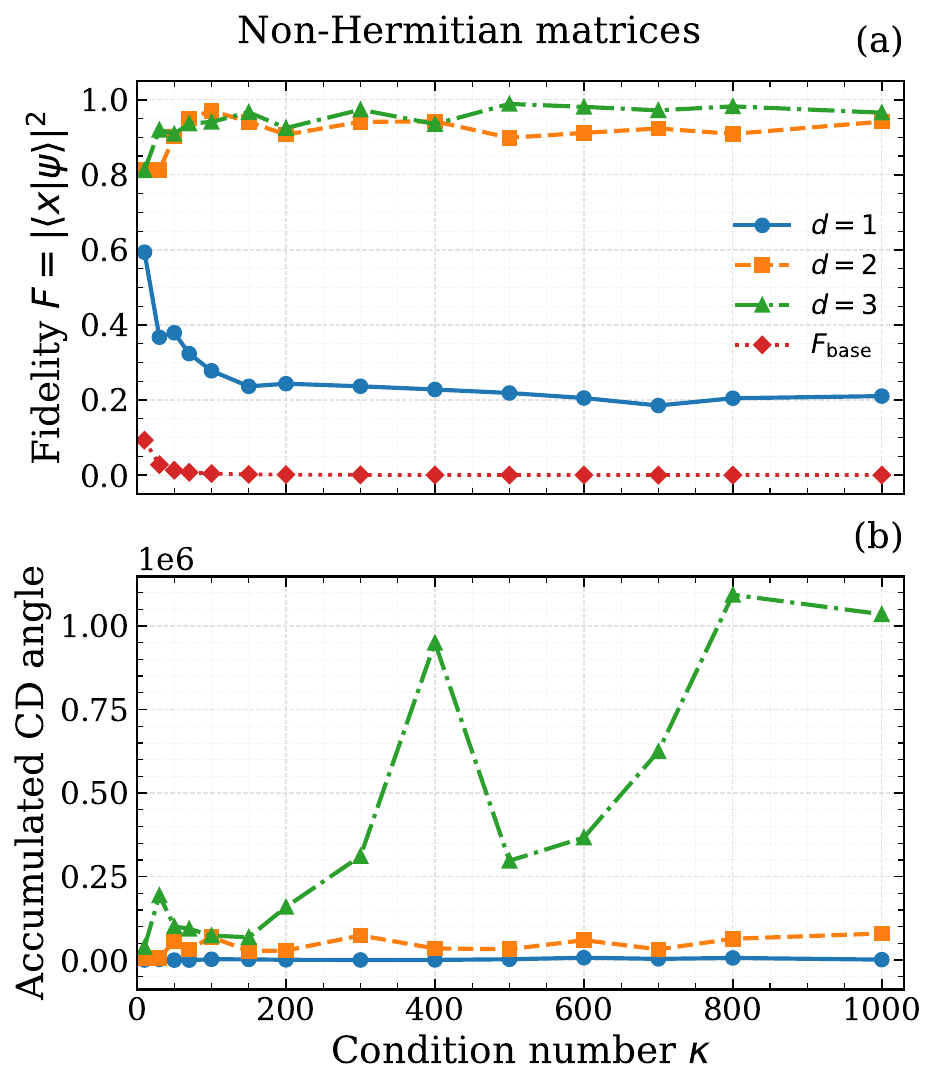}
    \caption{
    (a) Fidelities achieved by the counterdiabatic QLSP solver for non-Hermitian matrices of dimension $16\times16$ constructed according to An \& Lin's prescription \cite{An_Lin}. We considered AGP expansion orders $d\in\{1,2,3\}$ and a maximum number of Trotter layers $M_{\mathrm{max}}=4$. The preconstants $a_k$ of the CD coefficients were obtained by optimization with respective bounds $|a_k| \in \{100.0, 500.0, 1000.0\}$.
    (b) Corresponding query cost of accumulated CD angles.
    }
    \label{fig:nonHermitian_F2_and_cost}
\end{figure}

The non-Hermitian results are shown in fig.\ref{fig:nonHermitian_F2_and_cost}. The most notable result is obtained for $d=3$, for which the squared full-state fidelity remains close to $F\approx0.98$ throughout the large-$\kappa$ regime. This is significantly higher than the corresponding $d=3$ plateau observed for the Hermitian PD case. We conjecture that the non-Hermitian construction (see SI) might have a particularly favorable geometry, yielding an AGP with a particularly simple form. A detailed investigation of this conjecture is postponed to future work. Nonetheless, this particular behavior for the non-Hermitian case comes with the expected resource tradeoff of substantially larger CD angles. Such overhead is qualitatively consistent with other numerical tests in the QLSP literature \cite{Costa2025, An_Lin} and with the general fact that non-Hermitian constructions require additional resources for both quantum and classical linear solvers.

Remarkably, both Hermitian and non-Hermitian results were obtained by using a fixed maximum number of $M_{\mathrm{max}} = 6$ Trotter layers. This does not imply, however, that the accumulated angle of each layer is small (as the cost curves suggest) but only that considering few time instants in the time-discretization is sufficient to achieve interesting results.

\section{Discussion}

We established complexity bounds for the digital simulation of counterdiabatic dynamics using first-order Trotterization in terms of the strength of the driving coefficients and the schedule function defining the corresponding adiabatic path. For a fixed-order nested-commutator approximation to the adiabatic gauge potential, we showed that the resulting CD dynamics can be digitally simulated with query complexity $\mathcal O(\beta_{\max}\sqrt{\Lambda}+(\Lambda/\epsilon_{\mathrm{dig}})\log(\Lambda/\epsilon_{\mathrm{dig}}))$, where $\Lambda$ depends on the rate of change of the schedule function, the CD coefficients and their respective derivatives. By combining a gap-adapted schedule with inverse-gap CD coefficients, we further showed that
\[
M = \mathcal O\left(
\frac{L_{\max}^2\mathcal N_\Delta^2}
{\epsilon_{\mathrm{dig}}}
\right)
\]
Trotter layers suffice to approximate the continuous CD evolution, where $\mathcal N_\Delta=2\int_0^1 df\,\Delta_*^{-1}(f)$. This complements the work of Finzgar et al. \cite{Finzgar}, which provides resource bounds for the quality of the AGP approximation but does not consider the cost of digital Hamiltonian simulation. 

An important feature of this result is that the digital simulation cost depends on the entire gap profile rather than exclusively on its minimum value. For instance, consider two gap profiles with the same minimum value $\delta$, given by $\Delta_*(f)=\delta$ and $\Delta_*(f)=1-f+\delta f$. While the former yields $\mathcal N_\Delta=\mathcal O(\delta^{-1})$, the latter yields $\mathcal N_\Delta=\mathcal O(\log(1/\delta))$. For bounded $L_{\max}$ and fixed digital precision, the corresponding bounds on the number of Trotter layers are therefore polynomial and polylogarithmic in $1/\delta$, respectively. This illustrates the advantage of retaining information about the entire gap profile when designing digitally efficient CD protocols.

Moreover, we showed that the CD evolution combined with subsequent eigenstate filtering provides a method for achieving high-precision state preparation whenever an $\Omega(1)$ overlap with the final eigenstate is achieved. Our results therefore establish a direct connection between the spectral structure of an adiabatic path and the resources required to shortcut this path digitally via counterdiabatic dynamics. Additionally, the possibility of tailoring the proportionality constants of the CD coefficients in terms of a set of fixed problem-dependent parameters might pave the way for the construction of efficient quantum algorithms based on CD driving.

As an application, we showed that, for constant block-encoding normalization factors, the CD preparation stage for the quantum linear system problem admits a sublinear query complexity in the condition number $\kappa$ for fixed digital preparation error. Provided constant overlap with the target state is attained, combining this procedure with eigenstate filtering yields a solver based on time-dependent Hamiltonian simulation achieving a query complexity of $\mathcal O(\kappa \log(1/\epsilon))$, which is optimal with respect to all relevant parameters. Establishing the resources required to achieve a sufficient condition for such overlap with fixed-order CD expansions remains nonetheless an open problem. However, our numerical simulations demonstrated that low-order CD expansions can produce substantial overlap with the actual QLSP solution using very few Trotter layers for a wide range of condition numbers. These results suggest that approximate CD dynamics can be practically useful without requiring high-precision reconstruction of the exact adiabatic gauge potential.

Finally, we note that our estimates assume efficient access to the Hamiltonian terms and exclude the classical cost of performing a bounded optimization of the preconstants in the CD coefficients. Explicit circuit constructions and complete end-to-end resource estimates remain subjects for future investigation. Nonetheless, our results suggest that counterdiabatic driving is not merely a technique for accelerating analog adiabatic evolution, but also a promising framework for designing efficient and flexible digital quantum algorithms.

\section{Methods}\label{sec:background}

We briefly review the main tools of the proposed algorithm: counterdiabatic driving and polynomial eigenstate filtering. For more details, we suggest refs.\cite{shortcuts_to_adiabaticity} and \cite{polyfilter}.

\subsection{Counterdiabatic driving}

To introduce counterdiabatic driving, we follow the formulation by Demirplak and Rice \cite{shortcuts_to_adiabaticity}. Let $H_{AD}(t)$ denote a reference Hamiltonian with instantaneous eigenvalues $E_n(t)$ and eigenstates $\ket{n(t)}$. It is convenient to introduce the parallel-transported basis
\begin{equation}
    \ket{n_\gamma(t)}
    =
    e^{i\gamma_n(t)}\ket{n(t)},
\end{equation}
where
\begin{equation}
    \gamma_n(t)
    =
    i\int_0^t dt'\,
    \langle n(t')|\partial_{t'}n(t')\rangle
\end{equation}
is the geometric (Berry's) phase. The unitary transformation
\begin{equation}
    W(t)
    =
    \sum_n
    \ket{n_\gamma(t)}
    \bra{n_\gamma(0)}
\end{equation}
defines a change to the moving frame in which the reference Hamiltonian is diagonal,
\begin{equation}
    \tilde H_{AD}(t)
    \equiv
    W^\dagger(t)H_{AD}(t)W(t)
    =
    \sum_n
    E_n(t)
    \ket{n_\gamma(0)}
    \bra{n_\gamma(0)}.
\end{equation}
Moreover, it also introduces an additional term generated by the motion of the instantaneous eigenbasis. This term is described by the AGP. For a Hamiltonian parametrized by $f$, the AGP can be written as
\begin{equation}\label{eq:H_CD}
    \mathcal A_f(f)
    =
    i\sum_n
    \left[
    \ket{\partial_f n}\bra{n}
    -
    \langle n|\partial_f n\rangle
    \ket{n}\bra{n}
    \right].
\end{equation}
Adding this operator to the reference dynamics cancels the diabatic couplings generated by the changing eigenbasis. Thus, for the time parametrization $f=f(s)$, with $s=t/T$, the counterdiabatic Hamiltonian takes the form given in eq.\eqref{eq:H_full}. Moreover, if $\mathcal A$ in that equation is the exact AGP, the dynamics follows the instantaneous eigenspace of $H_{AD}$ exactly, independently of how rapidly the reference Hamiltonian is varied.

As said in the main text, building the exact AGP is impractical. For this reason, we use the nested-commutator expansion explained in sec.\ref{subsec:CD_Trotter_analysis}. This construction can be understood directly from the spectral representation of the exact AGP (see \cite{Floquet_engineering}, SM). For $m\neq n$, differentiating
$H_{AD}(f)\ket{n(f)}=E_n(f)\ket{n(f)}$
gives
\begin{equation}\label{eq:exact_AGP}
    \langle m|\mathcal A(f)|n\rangle = -i\frac{\langle m|\partial_f H_{AD}|n\rangle}{\omega_{mn}},
\end{equation}
where $\omega_{mn}\equiv E_m-E_n$. On the other hand, the $j$-th nested commutator satisfies
\begin{equation}\label{eq:nested_commutators}
    \langle m|C_j|n\rangle
    =
    \omega_{mn}^{\,j}
    \langle m|\partial_f H_{AD}|n\rangle.
\end{equation}
Consequently, the nested-commutator ansatz amounts to approximating the inverse-frequency dependence of the exact AGP by an odd polynomial in $\omega_{mn}$, explaining why only odd nested commutators appear in eq.\eqref{eq:approximate_AGP}:
\begin{equation}\label{eq:approx_AGP_matrix_elements}
    \left| \langle m|
    \mathcal A-\mathcal A_d
    |n\rangle \right|
    =
    \left|
    \frac{1}{\omega_{mn}}
    +
    \sum_{k=1}^{d}
    \alpha_k
    \omega_{mn}^{2k-1}
    \right|
    \left| \langle m|
    \partial_f H_{AD}
    |n\rangle \right|.
\end{equation}
That is, when the relevant transition frequencies lie within $|\omega|\in[\Delta_{\mathrm{min}},\Omega]$, this becomes a polynomial approximation problem whose difficulty increases as the gap $\Delta_{\mathrm{min}}$ decreases. Naive approximations in the monomial basis can lead to rapidly growing coefficients as $\Delta_{\mathrm{min}}\rightarrow0$, potentially introducing large resource overheads in a digital implementation.

\subsection{Polynomial eigenstate filtering}\label{subsec:eigenstate_filtering}

Let $H$ be a Hermitian matrix with a known eigenvalue $\lambda_0$ whose eigenspace is separated from the next eigenvalue of the spectrum by a gap $\Delta$. Suppose that $H$ admits a block encoding of the form
\begin{equation}
    U_H =
    \begin{pmatrix}
        H/\beta_H & *\\
        * & *
    \end{pmatrix},
\end{equation}
where $\beta_H$ is the block-encoding constant for ensuring unitarity and $*$ denotes an unimportant block. Following Ref.\cite{polyfilter}, this block encoding can be used to construct an approximate block encoding of the projector $P_{\lambda_0}$ onto the $\lambda_0$-eigenspace of $H$. To this end, one introduces the shifted and normalized Hamiltonian
\begin{equation}
    \widetilde H
    =
    \frac{H-\lambda_0 I}{\beta_H+|\lambda_0|},
\end{equation}
for which the target eigenvalue is mapped to zero and the corresponding normalized spectral gap is $\widetilde\Delta = \Delta/(\beta_H+|\lambda_0|)$. The projector $P_{\lambda_0}$ can then be approximated by a normalized Chebyshev polynomial $R_\ell(\widetilde H;\widetilde\Delta)$ of degree $2\ell$, chosen such that $R_\ell(0;\widetilde\Delta)=1$ while suppressing the spectrum outside the target eigenspace to accuracy $\epsilon$. It can be shown that the resulting filtering procedure requires
\begin{equation}
    \mathcal O\!\left(
    \frac{\beta_H+|\lambda_0|}{\Delta}
    \log\frac{1}{\epsilon}
    \right)
\end{equation}
queries to the block encoding of $H$, together with only a small constant number of additional ancilla qubits \cite{polyfilter}. For the case $\lambda_0=0$, which is the relevant setting for the QLSP Hamiltonians considered here, this reduces to
\begin{equation}
    \mathcal O\!\left(\frac{\beta_H}{\Delta}\log\frac{1}{\epsilon}\right) 
    =
    \mathcal O \left(\beta_H \kappa \log \frac{1}{\epsilon}\right)
\end{equation}
queries, where we used the gap lower bound in eq.\eqref{eq:gap_lower_bound}.

To see how this filtering step can be used, consider a normalized trial state
\begin{equation}
    \ket{\psi}
    =
    \gamma\ket{\psi_{\lambda_0}}
    +
    \ket{\psi_{\lambda_0}^\perp},
\end{equation}
where $\ket{\psi_{\lambda_0}}$ belongs to the target eigenspace, $\langle\psi_{\lambda_0}|\psi_{\lambda_0}^\perp\rangle=0$, and
$|\gamma|>0$. Applying the approximate projector suppresses the component orthogonal to the target eigenspace,
\begin{equation}
    R_\ell(\widetilde H;\widetilde\Delta)\ket{\psi}
    =
    \gamma\ket{\psi_{\lambda_0}}
    +
    \mathcal O(\epsilon).
\end{equation}
Upon postselection of the filtering ancilla, the target component is therefore obtained with probability
$|\gamma|^2+\mathcal O(\epsilon)$. In particular, if the trial state has constant overlap with the target eigenspace,
$|\gamma|=\Omega(1)$, the filtering succeeds with constant probability and does not introduce any additional asymptotic dependence beyond the logarithmic factor in $1/\epsilon$.

\section{Data availability}

All numerical data presented in this article and its Supplementary Information can be reproduced using the publicly available code described below.

\section{Code availability}

The solver implementations and scripts used to perform the numerical experiments and generate the figures are available at \url{https://github.com/bentomontenegro/cd_qlsp_solver}.

\bibliography{references}

\section{Acknowledgments}
This study was funded by the São Paulo Research Foundation (FAPESP) through Grant Nos.~2024/00998-6 (F.F.F. and M.C.O; CRISQuaM -- FAPESP Research, Innovation and Dissemination Center, RIDC/CEPID), and 2025/15490-0 (F.F.F.; QuantaNet -- FAPESP Thematic Project Grant). F.F.F. and M.C.O. also acknowledge partial financial support from the Conselho Nacional de Desenvolvimento Científico e Tecnológico (CNPq) through the National Institute of Science and Technology for Applied Quantum Computing, Grant No.~408884/2024-0. B.M and F.F.F. also acknowledge Edson Amaro Junior and José Adenaldo Bittencourt for insightful support in practical decisions and project management. The authors acknowledge the use of OpenAI's ChatGPT as an auxiliary tool for mathematical discussions, numerical code development, and manuscript preparation.

\section{Author contributions}

B.M. conceived the algorithm, developed the theoretical results, performed the numerical simulations, and wrote the manuscript. M.C.O. and F.F.F. supervised the research and contributed to the discussion, writing and interpretation of the results. All authors reviewed and approved the manuscript.

\section{Competing interests}

The authors declare no competing interests.

\section{Supplementary information}

The Supplementary Information contains detailed proofs of theoretical results and additional numerical results.

\end{document}


\maketitle

\section*{Summary}
This Supplementary Information provides detailed proofs of the complexity bounds established in the main text, the extension of the Hamiltonian-based quantum linear system construction to general non-Hermitian matrices, details about the numerical results in the text and supplementary numerical results.

\tableofcontents

\section{Error bounds for time-dependent Hamiltonian simulation}

\subsection{Problem definition}

Here we provide an explicit derivation of the errors associated with time-discretization and termwise splitting in a first-order Trotter decomposition. Our aim is to simulate the dynamics of a quantum system whose Hamiltonian is $H = \sum_{k=1}^\ell H_k$ for a required simulation time $T$. We first assume that the terms $H_k$ (and, consequently, $H$) time-independent and relax this condition later.

\subsection{Splitting error for a Hamiltonian containing two terms}\label{sec:H_2_time_independent_terms}

For now, let $H \equiv H_1 + H_2$ for simplicity, and subdivide the total simulation time $T$ into $M$ sub-intervals of equal length $\delta t$: $T = M\delta t$. Let us first calculate the error in approximating $U(\delta t) = e^{-i (H_1 + H_2) \delta t}$ by the product $\tilde U (\delta t) = e^{-i H_1 \delta t} e^{-i H_2 \delta t}$.

By using the definition of the exponential of an operator $e^{A} = \sum_{k=0}^\infty \frac{A^k}{k!}$ and writing down explicitly only terms up to $O(\delta t^2)$, we can write
\begin{equation}
    \begin{split}
        U(\delta t) = I - i (H_1 + H_2) \delta t -\frac{1}{2} (H_1 + H_2)^2 \delta t^2 + O(\delta t^3),
    \end{split}
\end{equation}
and
\begin{equation}
    \begin{split}
        \tilde U(\delta t) &= \Bigg[ I - i H_1 \delta t - \frac{1}{2} H_1^2 \delta t^2 + O(\delta t^3) \Bigg] \Bigg[ I - i H_2 \delta t - \frac{1}{2} H_2^2 \delta t^2 + O(\delta t^3) \Bigg],\\
        &= I - i H_2 \delta t - \frac{1}{2} H_2^2 \delta t^2 - i H_1 \delta t - H_1 H_2 \delta t^2 - \frac{1}{2} H_1^2 \delta t^2 + O(\delta t^3),\\
        &= I - i (H_1 + H_2) \delta t - \frac{1}{2} (H_1^2 + H_2^2 + 2 H_1 H_2) \delta t^2 + O(\delta t^3).
    \end{split}
\end{equation}
Now expand $(H_1 + H_2)^2 = H_1^2 + H_2^2 + H_1 H_2 + H_2 H_1$ (recall that for two operators/matrices, $[A, B] = AB - BA \neq 0$). Then, by subtracting the two equations we get
\begin{equation}
    \begin{split}
        U(\delta t) - \tilde U(\delta t) &= -\frac{1}{2} (H_1^2 + H_2^2 + H_1 H_2 + H_2 H_1) \delta t^2 + \frac{1}{2} (H_1^2 + H_2^2 + 2 H_1 H_2) \delta t^2 + O(\delta t^3),\\
        &= \frac{1}{2} (H_1 H_2 - H_2 H_1) \delta t^2 + O(\delta t^3),\\
        &= \frac{1}{2} [H_1, H_2] \delta t^2 + O(\delta t^3).
    \end{split}
\end{equation}
Hence, the approximation error is
\begin{equation}\label{eq:one_layer_error}
    \norm{ U(\delta t) - \tilde U(\delta t) } = \frac{1}{2} \norm{ [H_1, H_2] } \delta t^2 + O(\delta t^3).
\end{equation}
But since for the spectral norm\footnote{The spectral norm is defined as $\norm{A} = \max_{\norm{\ket{x}}=1} \norm{A\ket{x}} = \sqrt{\lambda_{\max}(A^\dagger A)}$. Equivalently, it is the largest singular value of $A$. If $A$ is Hermitian, then $\norm{A} = \max_i |\lambda_i(A)|$.}, $\norm{ A B } \leq \norm{A}\norm{B}$ and $\norm{ A + B } \leq \norm{A} + \norm{B}$, so that
\begin{equation}\label{eq:commutator_bound}
    \begin{split}
        \norm{ [H_1, H_2] } &= \norm{ H_1 H_2 - H_2 H_1 },\\
        &\leq \norm{ H_1 H_2 } + \norm{ H_2 H_1 },\\
        &\leq 2 \norm{H_1} \norm{H_2},\\
        &\leq 2 (\max \{ \norm{H_1}, \norm{H_2} \})^2,
    \end{split}
\end{equation}
eq.\eqref{eq:one_layer_error} yields the condition
\begin{equation}
    \norm{ U(\delta t) - \tilde U(\delta t) } \leq (\nu \delta t)^2,
\end{equation}
where $\nu \equiv \max\{\norm{H_1}, \norm{H_2}\}$ and we supposed $\delta t$ small enough so that any term $O(\delta t^3)$ can be neglected.

Now, since $T = M \delta t$, the exact total time-evolution operator can be written as
\begin{equation}
    \begin{split}
        U(T) &= e^{-i (H_1 + H_2) M \delta t},\\
        &= \Big[ e^{-i (H_1 + H_2) \delta t} \Big]^M,\\
        &= U(\delta t)^M.
    \end{split}
\end{equation}
In particular, we want to evaluate the error in approximating it by
\begin{equation}
    \begin{split}
        \tilde U(T) &= \Big( e^{-i H_1 \delta t} e^{-i H_2 \delta t} \Big)^M,\\
        &= \tilde U(\delta t)^M.
    \end{split}
\end{equation}
So, to understand the global error throughout the evolution we need to analyze $\norm{U(\delta t)^M - \tilde U(\delta t)^M}$. Since we know how to bound the norm of a sum with a sum of the norms, it is useful to use the following telescoping identity. Consider two arbitrary operators $A$ and $B$. Then we can write
\begin{equation}
    \begin{split}
        A^M - B^M &= (A^M - A^{M-1} B) + (A^{M-1} B - A^{M-2} B^2) + ... + (A B^{M-1} - B^M),\\
        &= A^{M-1} (A - B) + A^{M-2} (A - B) B + ... + (A - B) B^{M-1},\\
        &= \sum_{m=0}^{M-1} A^{M-1-m} (A - B) B^m.
    \end{split}
\end{equation}

Using this, together with the fact that a unitary operator satisfies $\norm{U}^2 = \norm{U^\dagger U} = \norm{I} = 1$, we have
\begin{equation}
    \begin{split}
        \norm{U(T) - \tilde U(T)} &= \norm{ U(\delta t)^M - \tilde U(\delta t)^M },\\
        &= \norm{ \sum_{m=0}^{M-1} U(\delta t)^{M-1-m} [U(\delta t) - \tilde U(\delta t)] \tilde U(\delta t)^m },\\
        &\leq \sum_{m=0}^{M-1} \norm{ U(\delta t)^{M-1-m} [U(\delta t) - \tilde U(\delta t)] \tilde U(\delta t)^m },\\
        &\leq \sum_{m=0}^{M-1} \norm{ U(\delta t) }^{M-1-m} \norm{ U(\delta t) - \tilde U(\delta t) } \norm{\tilde U(\delta t)}^m,\\
        &= M \norm{ U(\delta t) - \tilde U(\delta t) },\\
        &\leq M \nu^2 (\delta t)^2,\\
        &= M \nu^2 \frac{T^2}{M^2},\\
        &= \frac{\nu^2 T^2}{M}.
    \end{split}
\end{equation}
Hence, if we want the error of our simulation to be at most $\epsilon$, we must impose $\norm{U(T) - \tilde U(T)} \leq \epsilon$. To satisfy this condition, it is sufficient to choose $M \geq \nu^2 T^2/\epsilon = O(T^2)$ Trotter layers. However, this is a \textit{sufficient}, not \textit{necessary} condition. In practice, fewer layers might be enough. Finally, note that a tighter bound can be obtained if we drop the bound in eq.\eqref{eq:commutator_bound} (which is equivalent to replacing $\nu$ with $\sqrt{\frac{1}{2}\norm{[H_1, H_2]}}$ in the final result).

\subsection{Splitting error for a Hamiltonian containing many terms}\label{sec:H_many_time_independent_terms}

Now assume the Hamiltonian is a sum of $\ell$ time-independent terms, $H = \sum_{k=1}^\ell H_k$. By subdividing the total simulation time as in the previous section, we want to approximate at each layer $U(\delta t) = e^{-i \big( \sum_{k=1}^\ell H_k \big) \delta t}$ by $\tilde U(T) = \prod_{k=1}^\ell e^{-i H_k \delta t}$.

We start again by expanding the two operators up to second order:
\begin{equation}
    \begin{split}
        U(\delta t) &= I - i \sum_{k=1}^\ell H_k \delta t - \frac{1}{2} \sum_{j, k=1}^\ell H_j H_k \delta t^2 + O(\delta t^3),\\
        & = I - i \sum_{k=1}^\ell H_k \delta t -\frac{1}{2} \sum_{k=1}^\ell H_k^2 \delta t^2 - \frac{1}{2} \sum_{j<k} (H_j H_k + H_k H_j) \delta t^2 + O(\delta t^3),
    \end{split}
\end{equation}
and
\begin{equation}
    \tilde U(\delta t) = \Bigg[ I - i H_1 \delta t - \frac{1}{2} H_1^2 \delta t^2 + O(\delta t^3) \Bigg] ... \Bigg[ I - i H_\ell \delta t - \frac{1}{2} H_\ell^2 \delta t^2 + O(\delta t^3) \Bigg].
\end{equation}
Collecting the terms up to second order yields
\begin{equation}
    \tilde U(\delta t) = I - i \sum_{k=1}^\ell H_k \delta t - \frac{1}{2} \sum_{k=1}^\ell H_k^2 \delta t^2 - \sum_{j<k} H_j H_k \delta t^2 + O(\delta t^3).
\end{equation}
But subtracting the two expansions, the identity, the first order and the $H_k^2$ terms cancel, yielding
\begin{equation}
    \begin{split}
        U(\delta t) - \tilde U(\delta t) &= \frac{1}{2} \sum_{j<k} (H_j H_k - H_k H_j) \delta t^2 + O(\delta t^3),\\
        &= \frac{1}{2} \sum_{j<k} [H_j, H_k] \delta t^2 + O(\delta t^3).
    \end{split}
\end{equation}
Therefore, neglecting terms of $O(\delta t^3)$, the one-layer approximation error satisfies the bound
\begin{equation}
    \begin{split}
        \norm{ U(\delta t) - \tilde U(\delta t) } &\leq \frac{1}{2} \norm{ \sum_{j<k} [H_j, H_k] } \delta t^2,\\
        &\leq \frac{1}{2} \sum_{j<k} \norm{ [H_j, H_k] } \delta t^2.
    \end{split}
\end{equation}

To obtain the global error over all layers, we can use the same argument as in the previous section: note that $U(T) = U(\delta t)^M$ and $\tilde U(T) = \tilde U(\delta t)^M$, so that the same telescoping identity yields
\begin{equation}
    \norm{U(T) - \tilde U(T)} \leq \frac{T^2}{2M} \sum_{j<k} \norm{[H_j, H_k]}.
\end{equation}
Therefore, if we want the global error to be at most $\epsilon$, we can impose $\norm{U(T) - \tilde U(T)} \leq \epsilon$ and conclude that choosing
\begin{equation}
    M \geq \frac{\nu T^2}{\epsilon},
\end{equation}
layers is sufficient for this goal. Here $\nu \equiv (1/2)\sum_{j<k}\norm{[H_j, H_k]}$.

\subsection{Time-dependent Hamiltonian}

\subsubsection{Time-discretization error}

Let $H(t)$ be a time-dependent Hamiltonian. In this case, the exact time-evolution operator is
\begin{equation}
    U(T) = \mathcal T e^{- i \int_0^T H(t') dt'},
\end{equation}
where $\mathcal T$ is the time-ordering operator, which ensures that earlier-time Hamiltonians are applied first. Now let us again discretize the total runtime $T$ into $M$ subintervals of length $\delta t = T/M$ and write $t_m = m \delta t$, $m = 1, ..., M$. Now, by fixing $H(t)$ at each instant $t_m$, we can approximate $H(t)$ by the piecewise constant Hamiltonian $\tilde H(t) = H(t_m)$ in the interval $[t_{m-1}, t_m]$. For example, for $t \in (t_2, t_3]$, we approximate $H(t)$ by $\tilde H(t) = H(t_3)$, and so on. Our aim is to find the error in approximating the exact time-evolution operator by
\begin{equation}
    \begin{split}
        \tilde U(T) &= e^{-i H(t_M) \delta t} ... e^{-i H(t_1) \delta t},\\
        &= \prod_{m=1}^M e^{-i H(t_m) \delta t}.
    \end{split}
\end{equation}
Note that later times appear on the left, as required by $\mathcal T$.

Inside the interval $(t_{m-1}, t_m]$, $\tilde H(t) = H(t_m)$ is constant, so that inside this interval the time-evolution is governed by $\tilde U(t, 0) = e^{-i H(t_m) (t - t_{m-1})} = e^{-i H(t_m) \delta t}$, where $t \in (t_{m-1}, t_m]$. The total evolution from $t=0$ to $t_m$ can then be written as
\begin{equation}
    \tilde U(t, 0) = e^{-i H(t_m) (t - t_{m-1})} \tilde U(t_{m-1}, 0),
\end{equation}
where $\tilde U(t_{m-1}, 0) = \tilde U(t_{m-1}, t_{m-2}) \tilde U(t_{m-2}, t_{m-3}) ... \tilde U(t_1, 0)$ contains all evolutions until $t = t_{m-1}$. Differentiating this last equation with respect to $t$ we obtain
\begin{equation}
    \begin{split}
        \frac{d}{dt} \tilde U(t, 0) &= -i \tilde H(t_m) e^{-i H(t_m) \delta t} \tilde U(t_{m-1}, 0),\\
        &= -i \tilde H(t_m) \tilde U(t, 0).
    \end{split}
\end{equation}
Likewise, for the exact time-evolution operator,
\begin{equation}
    \frac{d}{dt} U(t, 0) = i U(T, t) H(t).
\end{equation}
Our aim is to use these two identities to derive a time-dependent analogue of the telescoping identity considered in the previous sections. 

Start by defining $F(t) = U(T, t) \tilde U(t, 0)$ and noting that, from $U(T, T) = \tilde U(0, 0) = I$, $F(0) = U(T, 0) = U(T)$ and $F(T) = \tilde U(T, 0) = \tilde U(T)$ (hence, $F$ evolves from the final exact time-evolution operator to the final approximate time-evolution operator). Differentiating $F$ with respect to $t$ yields
\begin{equation}
    \frac{d F(t)}{dt} = i U(T, t) [H(t) - \tilde H(t)] \tilde U(t, 0).
\end{equation}
Then integrating both sides we find
\begin{equation}
    \begin{split}
        F(T) - F(0) &= \tilde U(T) - U(T), \\
        &= i \int_0^T U(T, t) [H(t) - \tilde H(t)] \tilde U(t, 0) dt,
    \end{split}
\end{equation}
which, by taking the norm and using unitarity ($\norm{U} = \norm{\tilde U} = 1$), gives
\begin{equation}
    \norm{ U(T) - \tilde U(T) } \leq \int_0^T \norm{ H(t) - \tilde H(t) } dt.
\end{equation}

Now suppose $H(t)$ is differentiable. Splitting the integral in this last equation and defining $L = \max_{t\in[0,T]} \norm{\dot H(t)}$, we obtain
\begin{equation}
    \begin{split}
        \norm{ U(T) - \tilde U(T) } &\leq \sum_{m=1}^M \int_{t_{m-1}}^{t_m} \norm{H(t) - H(t_m)} dt,\\
        &= \sum_{m=1}^M \int_{t_{m-1}}^{t_m} \norm{ \int_t^{t_m} \dot H(\tau) d\tau } dt,\\
        &\leq \sum_{m=1}^M \int_{t_{m-1}}^{t_m} L (t_m - t) dt,\\
        &\leq \sum_{m=1}^M L \frac{(t_m - t_{m-1})^2}{2},\\
        &= \frac{M L \delta t^2}{2},\\
        &= \frac{M L T^2}{2 M^2},\\
        & = \frac{L T^2}{2 M}.
    \end{split}
\end{equation}
Therefore, to obtain an error at most $\epsilon$, it is sufficient to choose $M \geq L T^2/2M$.

Consider the particular example $H = H(f(s)) = (1 - f(s)) H_0 + f(s) H_1$, which is standard in adiabatic quantum computation. If $s = t/ T$ and $H_0$ and $H_1$ are time-independent, we have
\begin{equation}
    \begin{split}
        \frac{d H(f(s))}{dt} &= \frac{ds}{dt} \frac{d H(f(s))}{ds},\\
        &= \frac{1}{T} f'(s) \frac{\partial H}{\partial f},
    \end{split}
\end{equation}
so that
\begin{equation}
    \max_s \norm{ \frac{d H}{dt} } = \frac{1}{T} \max_{s\in[0,1]} |f'(s)| \norm{ H_1 - H_0 }.
\end{equation}

\subsubsection{Splitting error}

In the last section we found the error associated with discretizing the integral in the exact time-evolution operator into a product of time-independent exponentials. Now we want to consider the case where the Hamiltonian is composed of two terms, $H(t) = H_1(t) + H_2(t)$. In this case, we found that writing the approximation
\begin{equation}
    \tilde U(T) = \prod_{k=1}^M e^{-i [H_1(t_m) + H_2(t_m)] \delta t},
\end{equation}
yields a discretization error of $O(T^2/M)$, where $T = M \delta t$. But now we want to bound the extra error associated with splitting each layer into a product of exponentials. That is, we want to bound
\begin{equation}
    \tilde V(t) = \prod_{m=1}^M e^{-i H_1(t_m) \delta t} e^{-i H_2(t_m) \delta t}.
\end{equation}

Like in the previous sections, denote by $U(T)$ the exact time evolution. We want to evaluate $\norm{U(T) - \tilde V(T)}$. First, note that
\begin{equation}
    \begin{split}
        \norm{U(T) - \tilde V(T)} &= \norm{U(T) - \tilde U(T) + \tilde U(T) - \tilde V(T)},\\
        &\leq \underbrace{\norm{U(T) - \tilde U(T)}}_{\text{discretization error}} + \underbrace{\norm{\tilde U(T) - \tilde V(T)}}_{\text{splitting error}}.
    \end{split}
\end{equation}

Although now the layers are different from one another, we can repeat a similar analysis to sec.\ref{sec:H_2_time_independent_terms}. First write $A_m = e^{-i \sum_{k=1}^M H_k(t_m) \delta t}$ and $B_m = \prod_{k=1}^M e^{-i H(t_m) \delta t}$. Then $\tilde U(T) = A_M ... A_1$ and $\tilde V(T) = B_M ... B_1$, so that 
\begin{equation}
A_M ... A_1 - B_M ... B_1 = \sum_{m=1}^M A_M ... A_{m+1} (A_m - B_m) B_{m-1} ... B_1.
\end{equation}
Since all factors are unitary, for fixed time $t_m$ we have
\begin{equation}
    \begin{split}
        \norm{\tilde U(T) - \tilde V(T)} &\leq \sum_{m=1}^M \norm{ A_m - B_m },\\
        &\leq \frac{\delta t^2}{2} \sum_{j<k} \norm{[H_j, H_k]} + O(\delta t^3),
    \end{split}
\end{equation}
where the last line follows from ordinary one-layer analysis. Therefore, by the same argument of sec.\ref{sec:H_many_time_independent_terms}, it is straightforward to show that
\begin{equation}
    \norm{ U(T) - \tilde V(T) } \leq \frac{T^2}{2M} \max_{t \in [0, T]} \norm{ H_1'(t) + H_2'(t) } + \frac{T^2}{2M} \max_{t \in [0, T]} \norm{ [H_1(t), H_2(t)] }.
\end{equation}
As expected, if the two terms commute, there is no error associated with the splitting (because $e^{A + B} = e^{A} e^{B}$ when $[A, B]= 0$). Finally, by considering the standard rescaling of time $s = t/T$ (which implies $d/dt \to (1/T) d/ds$) and a Hamiltonian with a polynomial number of time-dependent terms, $H(t) = \sum_{k} H_k(t)$, it is also straightforward to write down the final bound
\begin{equation}
    \norm{ U(T) - \tilde V(T) } \leq \frac{T}{2M} \max_{s \in [0, 1]} \norm{ \sum_k H'_k(s) } + \frac{T^2}{2M} \max_{s \in [0, 1]} \sum_{j < k} \norm{ [H_j(s), H_k(s)] },
\end{equation}
where now the derivatives are taken with respect to $s$. This means that, in order to achieve a target precision $\epsilon$, we need $O(T + T^2)$ layers.

\section{Proof of Theorem 1}
\label{si:trotter_layers}

\begin{proof}
For fixed $d$, $\|H_{AD}\|=\mathcal O(1)$, $\|\partial_f H_{AD}\|=\mathcal O(1)$, and $\|\partial_f^2 H_{AD}\|=\mathcal O(1)$, together with the standard commutator bound $\|[A,B]\|\leq 2\|A\|\|B\|$, it is straightforward to show that
\[
\|C_j\|,\quad \|\partial_f C_j\|,\quad \|[C_j,C_k]\|=\mathcal O(1).
\]
Moreover, from the definition of $\Lambda$, we have
\[
\begin{aligned}
    &|f'(s)| \leq \sqrt{\Lambda},\\
    &|f'(s)\alpha_k(f(s))| \leq \sqrt{\Lambda},\\
    &\left|\frac{d}{ds}\left(f'(s)\alpha_k(f(s))\right)\right|
    \leq \Lambda,
\end{aligned}
\]
for all $s\in[0,1]$ and $k=1,\ldots,d$. Since $f(1)-f(0)=1$, the mean value theorem further implies
\[
    \Lambda\geq\max_s|f'(s)|^2\geq1.
\]

\noindent \textit{Discretization error} --- For the error associated with discretizing the Hamiltonian in time, we have
\[
\begin{aligned}
&\frac{T}{2M}\max_s
\left\|
\frac{dH_{AD}}{ds}
+\frac{1}{T}\frac{d}{ds}
\left(f'(s)\mathcal A_d(s)\right)
\right\|\\
&\leq
\frac{T}{2M}\max_s
\left\|
\frac{df}{ds}\frac{\partial H_{AD}}{\partial f}
\right\|
+\frac{1}{2M}\max_s
\left\|
\frac{d}{ds}(f'\mathcal A_d)
\right\|.
\end{aligned}
\]

Using the definition of $\Lambda$, the first term on the RHS satisfies
\[
\begin{aligned}
\frac{T}{2M}\max_s
|f'(s)|\|\partial_f H_{AD}\|
&\leq
\frac{T\sqrt{\Lambda}}{2M}
\max_s\|\partial_f H_{AD}\|\\
&=\mathcal O\left(\frac{T\sqrt{\Lambda}}{M}\right).
\end{aligned}
\]
Thus, this contribution is suppressed by the short runtime in the impulse regime.

Now, for the second term on the RHS, we have
\[
f'(s)\mathcal A_d(s)
=i\sum_{k=1}^d
f'(s)\alpha_k(s)C_{2k-1}(s).
\]
Differentiating directly with respect to $s$,
\[
\begin{aligned}
\frac{d}{ds}(f'\mathcal A_d)
&=i\sum_{k=1}^d
\frac{d}{ds}(f'\alpha_k)C_{2k-1}\\
&\quad+
i\sum_{k=1}^d
(f')^2\alpha_k\partial_f C_{2k-1}.
\end{aligned}
\]
Therefore, since
\[
|f'(s)|^2|\alpha_k(s)|
=|f'(s)||f'(s)\alpha_k(s)|
\leq\Lambda,
\]
and the nested commutators and their derivatives have bounded norms, we obtain
\[
\begin{aligned}
\max_s\left\|
\partial_s(f'\mathcal A_d)
\right\|
&\leq
\Lambda\sum_{k=1}^d
\max_s\|C_{2k-1}\|\\
&\quad+
\Lambda\sum_{k=1}^d
\max_s\|\partial_f C_{2k-1}\|\\
&=\mathcal O(\Lambda).
\end{aligned}
\]
Consequently, the total discretization error satisfies
\[
\epsilon_{\mathrm{disc}}
=\mathcal O\left(
\frac{T\sqrt{\Lambda}+\Lambda}{M}
\right).
\]

\noindent \textit{AD-CD error} --- Since $H_{AD}$ and the nested commutators have norm $\mathcal O(1)$, we have
\[
\begin{aligned}
\epsilon_{\mathrm{AD-CD}}
&\leq\frac{T}{2M}\max_s
\left[
\sum_{k=1}^d|f'\alpha_k|
\|[H_{AD},C_{2k-1}]\|
\right]\\
&\leq\frac{T\sqrt{\Lambda}}{2M}
\sum_{k=1}^d
\max_s\|[H_{AD},C_{2k-1}]\|\\
&=\mathcal O\left(\frac{T\sqrt{\Lambda}}{M}\right).
\end{aligned}
\]
Therefore, this contribution is also suppressed by the short runtime in the impulse regime.

\noindent \textit{CD-CD error} --- From the definition of $\Lambda$, we have
\[
|f'(s)|^2|\alpha_j(s)\alpha_k(s)|
=|f'(s)\alpha_j(s)||f'(s)\alpha_k(s)|
\leq\Lambda.
\]
Consequently,
\[
\begin{aligned}
\epsilon_{\mathrm{CD-CD}}
&\leq\frac{1}{2M}\max_s
\left[
|f'(s)|^2\sum_{j<k}|\alpha_j(s)\alpha_k(s)|
\right.\\
&\qquad\qquad\left.
\times\|[C_{2j-1}(s),C_{2k-1}(s)]\|
\right]\\
&\leq\frac{\Lambda}{2M}
\sum_{j<k}\max_s
\|[C_{2j-1}(s),C_{2k-1}(s)]\|\\
&=\mathcal O\left(\frac{\Lambda}{M}\right).
\end{aligned}
\]
Note that when $d=1$ (that is, only a single CD term is considered), the error associated with this contribution vanishes.

Collecting the above results, the total error associated with our Trotter decomposition satisfies
\[
\|U-\widetilde U\|
=\mathcal O\left(
\frac{T\sqrt{\Lambda}+\Lambda}{M}
\right).
\]
Since $T=\mathcal O(\Delta_{\mathrm{min}})$, $\Delta_{\mathrm{min}}=\mathcal O(1)$, and $\Lambda\geq1$, we obtain
\[
\|U-\widetilde U\|
=\mathcal O\left(\frac{\Lambda}{M}\right).
\]
Therefore, it is sufficient to choose
\[
M=\mathcal O\left(
\frac{\Lambda}{\epsilon_{\mathrm{dig}}}
\right)
\]
Trotter layers to achieve digital preparation precision $\epsilon_{\mathrm{dig}}$.
\end{proof}

\section{Extension to non-Hermitian linear systems}
\label{si:nonhermitian}

In order to generalize the Hermitian PD construction for the quantum linear-system Hamiltonian, we follow the method introduced by \textit{Costa et al.} \cite{Costa2022}, which requires one less ancilla than the construction given by An \& Lin \cite{An_Lin}. The main idea is to perform the extension by introducing an additional dilation qubit, so that the Hamiltonian takes the form
\begin{equation}
    H(f) =
    \begin{pmatrix}
        0 & \mathbf A(f) Q_{\mathbf b}\\
        Q_{\mathbf b}\mathbf A(f) & 0
    \end{pmatrix},
\end{equation}
where
\begin{equation}
    \mathbf A(f)
    =
    (1-f)\sigma_z\otimes I_N+f\mathbf A,
    \qquad
    \mathbf A=
    \begin{pmatrix}
        0&A^\dagger\\
        A&0
    \end{pmatrix}.
\end{equation}
Here we adopt the Hermitian dilation convention above together with
\begin{equation}
    Q_{\mathbf b}
    =
    I_{2N}-\ket{1,\mathbf b}\bra{1,\mathbf b}.
\end{equation}
It is clear that the total Hilbert space is organized as
\begin{equation}
    \mathcal H=
    \mathcal H_{\mathrm{outer}}
    \otimes\mathcal H_{\mathrm{dil}}
    \otimes\mathcal H_{\mathrm{sys}}.
\end{equation}

The algorithm is initialized in $\ket{0,1,\mathbf b}$ and the instantaneous zero-energy eigenstate followed by the intended eigenpath can be written as
\begin{equation}
    \ket{\psi_0(f)}
    =
    \ket{0}_{\mathrm{outer}}
    \otimes
    \frac{\mathbf A(f)^{-1}\ket{1,\mathbf b}}
    {\|\mathbf A(f)^{-1}\ket{1,\mathbf b}\|},
\end{equation}
which interpolates, up to a global phase, between
\begin{equation}
    \ket{\psi_0(0)}=\ket{0,1,\mathbf b}
\end{equation}
and
\begin{equation}
    \ket{\psi_0(1)}=\ket{0,0,\mathbf x},
    \qquad
    \ket{\mathbf x}
    =
    \frac{A^{-1}\ket{\mathbf b}}
    {\|A^{-1}\ket{\mathbf b}\|}.
\end{equation}
Therefore, the QLSP solution is encoded in the joint outer and dilation-ancilla branch $\ket{0,0, :}$.

As in the Hermitian-PD construction, the zero-energy eigenspace is twofold degenerate. The unwanted zero-energy eigenstate is $\ket{1,1,\mathbf b}$ and satisfies
\begin{equation}
    H(f)\ket{1,1,\mathbf b}
    =
    \partial_fH(f)\ket{1,1,\mathbf b}
    =0.
\end{equation}
Consequently,
\begin{equation}
    C_{2k-1}(f)\ket{1,1,\mathbf b}=0
\end{equation}
for every $k$, ensuring that neither the reference Hamiltonian nor the approximate CD operators couple the intended evolution to this unwanted zero-energy eigenstate.

Furthermore, the anticommutation relation $\{\sigma_z\otimes I_N,\mathbf A\}=0$ implies
\begin{equation}
    \mathbf A(f)^2=
    \begin{pmatrix}
       (1-f)^2I_N+f^2A^\dagger A&0\\
       0&(1-f)^2I_N+f^2AA^\dagger
    \end{pmatrix}.
\end{equation}
Hence, assuming $\|A\|=1$, the spectral gap separating the zero-energy eigenspace from the remaining spectrum satisfies
\begin{equation}
    \Delta(f)\geq
    \sqrt{(1-f)^2+\left(\frac{f}{\kappa}\right)^2}
    \geq\frac{\Delta_*(f)}{\sqrt{2}}.
\end{equation}
Since this lower bound differs from the Hermitian-PD bound only by a constant factor, we can retain the same differential equation for the schedule $f(s)$ given in the main text.

\section{Details on the numerical results}
\label{si:numerics_details}

The linear systems considered in the main text were constructed following a prescription similar to that given by An \& Lin \cite{An_Lin} (Appendix F), using a single realization for each matrix class. The numerical reference solutions were obtained using the NumPy linear solver \cite{numpy_linalg_solver}, and the CD coefficients were optimized using SciPy's differential evolution algorithm \cite{scipy_differential_evolution}. Further implementation details can be found at \url{https://github.com/bentomontenegro/cd_qlsp_solver}.

\subsection{Hermitian PD matrices}

For the Hermitian positive-definite case, we construct matrices of the form
\begin{equation}
    A = U D U^\dagger,
\end{equation}
where $U$ is a real orthogonal matrix obtained by performing a QR factorization of a random matrix whose entries are independently drawn from a standard normal distribution, and $D=\mathrm{diag}(\lambda_1,\ldots,\lambda_N)$ is a diagonal matrix with uniformly spaced eigenvalues in the interval $[1/\kappa,1]$, namely,
\begin{equation}
    \lambda_j = \frac{1}{\kappa} + \frac{j-1}{N-1}\left(1-\frac{1}{\kappa}\right),
    \qquad j=1,\ldots,N.
\end{equation}
This construction ensures that $A$ is Hermitian positive-definite, with $\|A\|=1$ and $\|A^{-1}\|=\kappa$. The normalized input state $\ket{b}$ is chosen to have equal spectral weight on all eigenvectors of $A$,
\begin{equation}
    \ket{b} = \frac{1}{\sqrt{N}}\sum_{j=1}^N\ket{u_j},
\end{equation}
where $\{\ket{u_j}\}_{j=1}^N$ are the column vectors of $U$. For each realization, the matrix $U$ and the input state $\ket{b}$ are kept fixed as $\kappa$ varies, so that only the eigenvalues of $A$ change. This allows us to investigate the dependence of the algorithm's performance on the condition number without introducing additional variations in the eigenbasis or the input state.

\subsection{non-Hermitian matrices}

For the non-Hermitian case, we construct matrices using the singular value decomposition
\begin{equation}
    A = U\Sigma V^\dagger,
\end{equation}
where $U$ and $V$ are real orthogonal matrices independently generated following the same QR factorization procedure described above, and $\Sigma=\mathrm{diag}(\sigma_1,\ldots,\sigma_N)$ contains uniformly spaced singular values in the interval $[1/\kappa,1]$, namely,
\begin{equation}
    \sigma_j = \frac{1}{\kappa} + \frac{j-1}{N-1}\left(1-\frac{1}{\kappa}\right),
    \qquad j=1,\ldots,N.
\end{equation}
As in the Hermitian positive-definite case, this construction ensures that $\|A\|=1$ and $\|A^{-1}\|=\kappa$. The normalized input state $\ket{b}$ is chosen to have equal spectral weight on all left singular vectors of $A$,
\begin{equation}
    \ket{b}=\frac{1}{\sqrt{N}}\sum_{j=1}^N\ket{u_j},
\end{equation}
where $\{\ket{u_j}\}_{j=1}^N$ are the column vectors of $U$. For each realization, both $U$ and $V$, and consequently the input state $\ket{b}$, are kept fixed as $\kappa$ varies, so that only the singular values of $A$ change.

\section{Additional numerical results}
\label{si:additional_numerical_results}

We support the numerical evidence given in the main text with two additional tests. For the Hermitian PD and non-Hermitian cases, respectively, we follow the same constructions given by Lin \& Tong \cite{polyfilter} and Costa et al. \cite{Costa2025}.

\subsection{Hermitian PD Lin \& Tong prescription}

We start by constructing a real symmetric tridiagonal matrix $B$, whose off-diagonal entries $B_{j,j+1}=B_{j+1,j}$ are independently drawn from a uniform distribution in $[-1,0]$. The diagonal entries are chosen as
\begin{equation}
    B_{j,j} =
    \begin{cases}
        -B_{1,2}+\delta, & j=1,\\
        -B_{j,j-1}-B_{j,j+1}, & 1<j<N,\\
        -B_{N,N-1}+\delta, & j=N,
    \end{cases}
\end{equation}
where $\delta=10^{-8}$ ensures that $B$ is positive-definite while its smallest eigenvalue remains close to zero. Denoting the smallest and largest eigenvalues of $B$ by $\mu_{\min}$ and $\mu_{\max}$, respectively, we construct
\begin{equation}
    A=\frac{B+\sigma I}{\mu_{\max}+\sigma},
    \qquad
    \sigma=\frac{\mu_{\max}-\kappa\mu_{\min}}{\kappa-1},
\end{equation}
which ensures that $\|A\|=1$ and $\|A^{-1}\|=\kappa$. Following Lin \& Tong, the input state $\ket{b}$ is drawn uniformly from the unit sphere in $\mathbb R^N$ by sampling its components independently from a standard normal distribution and subsequently normalizing the resulting vector. For each realization, $B$ and $\ket{b}$ are kept fixed as $\kappa$ varies.

\begin{figure}[ht]
    \centering
    \includegraphics[width=\textwidth]{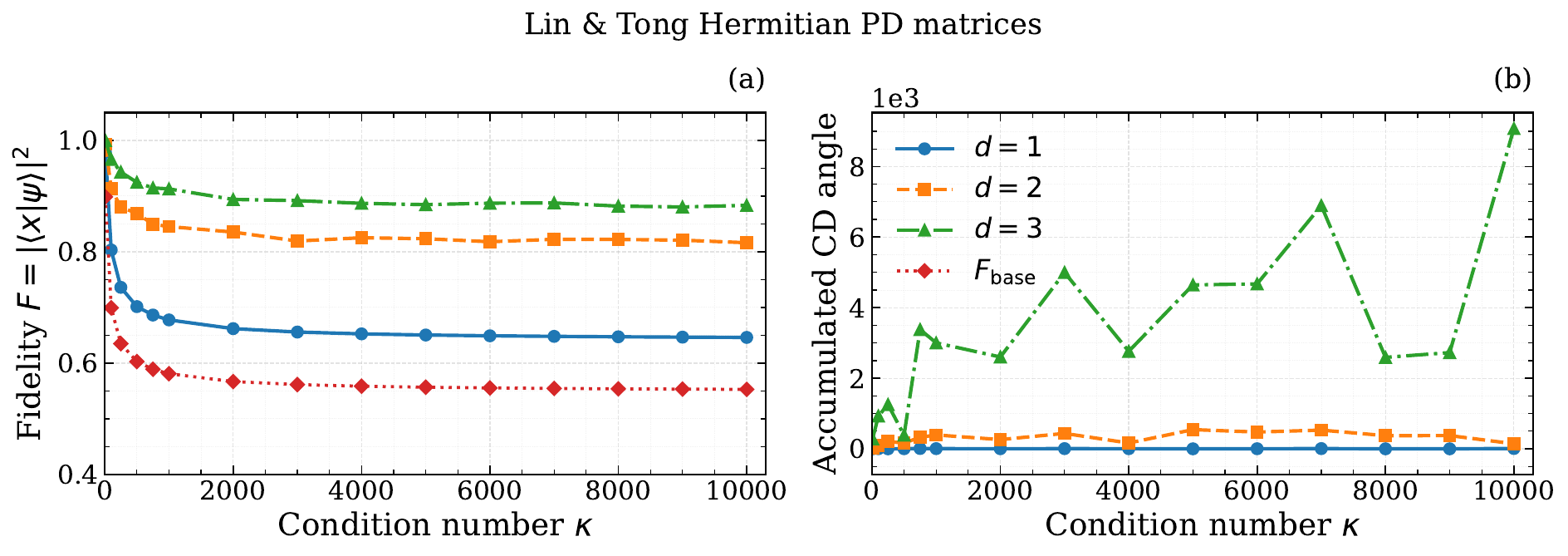}
    \caption{
    (a) Fidelities achieved by the counterdiabatic QLSP solver for Hermitian PD matrices of dimension $16\times16$ constructed according to Lin \& Tong's prescription \cite{polyfilter}. We considered AGP expansion orders $d\in\{1,2,3\}$ and a fixed number of Trotter layers $M=6$. The preconstants $a_k$ of the CD coefficients were obtained by optimization with symmetric bounds $|a_k| \in \{1.0, 50.0, 100.0\}$.
    (b) Corresponding accumulated CD angles.
    }
    \label{fig:LinTong_Hermitian_PD_F2_and_cost}
\end{figure}

An important difference between this prescription and that from An \& Lin considered in the main text concerns the distribution of eigenvalues. In contrast to the uniformly spaced spectrum of that construction, the present matrices can exhibit several eigenvalues close to the smallest one. Consequently, writing $\ket{b}=\sum_{j=1}^N c_j\ket{u_j}$, the QLSP solution
\begin{equation}
    \ket{x(\kappa)}=
    \frac{\displaystyle\sum_{j=1}^N c_j\lambda_j^{-1}(\kappa)\ket{u_j}}
    {\displaystyle\sqrt{\sum_{j=1}^N |c_j|^2\lambda_j^{-2}(\kappa)}}
\end{equation}
can retain significant contributions from eigenvectors other than the one associated with the smallest eigenvalue over a considerably larger range of condition numbers. For example, in the present tests we could identify a realization where the second-smallest eigenvalue asymptotically approaches $0.00261$, in contrast to $1/(N-1)\approx0.0667$. Depending on the spectral weights of $\ket{b}$, the normalized solution may therefore approach its asymptotic form more slowly as $\kappa$ increases and we may expect a slower fidelity stabilization with $\kappa$. For this reason, we can verify that the fidelity given by the CD evolution does not deteriorate by extending the range of condition numbers to $\kappa \in [10, 10000]$ and setting $T = 10^{-4}$, as required by the impulse-regime condition. The results of the test are summarized in fig.\ref{fig:LinTong_Hermitian_PD_F2_and_cost}.

\subsection{Non-Hermitian Costa et al. prescription}

Following the prescription of Costa et al. \cite{Costa2025}, we start by constructing a real $N\times N$ matrix $B$, whose entries are independently drawn as the sum of two random variables uniformly distributed in $[-1,1]$. We then perform the singular value decomposition
\begin{equation}
    B=U\Sigma V^\dagger,
    \qquad
    \Sigma=\mathrm{diag}(s_1,\ldots,s_N).
\end{equation}
Denoting the smallest and largest singular values of $B$ by $s_{\min}$ and $s_{\max}$, respectively, we construct
\begin{equation}
    A=U\widetilde{\Sigma}V^\dagger,
\end{equation}
where $\widetilde{\Sigma}=\mathrm{diag}(\tilde{s}_1,\ldots,\tilde{s}_N)$, with
\begin{equation}
    \tilde{s}_j=\frac{1}{\kappa}+
    \left(1-\frac{1}{\kappa}\right)
    \frac{s_j-s_{\min}}{s_{\max}-s_{\min}},
\end{equation}
which ensures that $\|A\|=1$ and $\|A^{-1}\|=\kappa$. The components of the input state $\ket{b}$ are independently drawn from a uniform distribution in $[0,1]$, and the resulting vector is subsequently normalized. For each realization, $U$, $V$, and $\ket{b}$ are kept fixed as $\kappa$ varies.

\begin{figure}[ht]
    \centering
    \includegraphics[width=\textwidth]{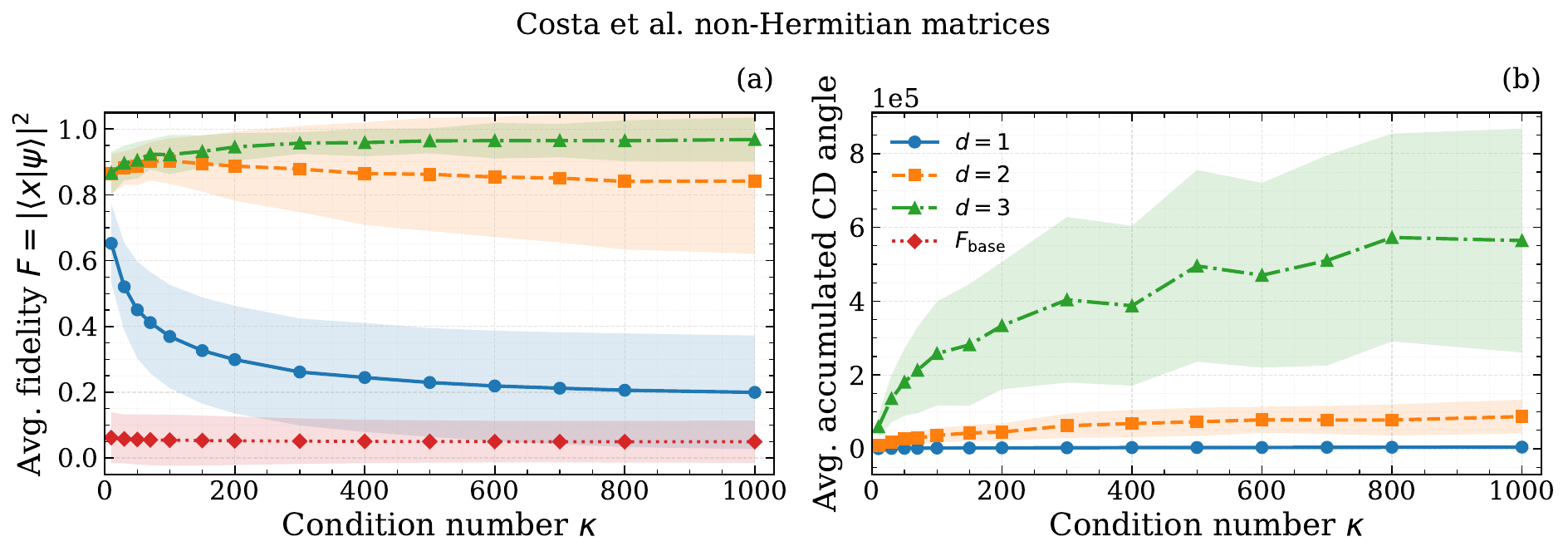}
    \caption{
    (a) Average fidelities achieved by the counterdiabatic QLSP solver for an ensemble of $100$ non-Hermitian matrices of dimension $16\times16$ constructed according to Costa et al.'s prescription \cite{Costa2025}. We considered AGP expansion orders $d\in\{1,2,3\}$, a fixed number of Trotter layers $M=4$, and an evolution time $T=10^{-3}$. The preconstants $a_k$ of the CD coefficients were obtained by optimization with symmetric bounds $|a_k|\leq100.0$, $500.0$, and $1000.0$ for $d=1,2,3$, respectively.
    (b) Corresponding average accumulated CD angles. The shaded regions in both panels represent the standard deviation computed over the 100 independent samples for each condition number.
    }
    \label{fig:Costa_nonHermitian_F2_and_cost}
\end{figure}

An important difference between this prescription and the non-Hermitian prescription considered in the main text is that both the distribution of singular values and the weights of $\ket{b}$ in the basis of left singular vectors vary across realizations. Consequently, the normalized QLSP solution may exhibit considerably different behavior as $\kappa$ increases, depending on the particular realization. To account for this variability and measure the robustness of the CD QLSP solver, we consider an ensemble of $100$ independent realizations for each condition number. The CD coefficients are optimized independently for each realization, and we report the arithmetic means and sample standard deviations of the resulting fidelities and accumulated CD angles in fig.\ref{fig:Costa_nonHermitian_F2_and_cost}.

\bibliographystyle{unsrt}
\bibliography{references}